\documentclass[11pt]{article}
\usepackage[T1]{fontenc}
\usepackage{xurl}
\usepackage[letterpaper,textwidth=5.93in,textheight=8.4in]{geometry}
\usepackage{amsmath,amssymb,amsthm,mathrsfs,graphicx, bm}
\usepackage[authoryear,round]{natbib}
\usepackage{bibunits}
\usepackage[colorlinks,allcolors=blue]{hyperref}
\usepackage{enumitem}
\usepackage{booktabs}
\newtheorem{theorem}{Theorem}
\newtheorem{lemma}{Lemma}
\newtheorem{corollary}{Corollary}
\newtheorem{proposition}{Proposition}
\theoremstyle{definition}
\newtheorem{definition}{Definition}
\newtheorem{algo}{Algorithm}
\theoremstyle{remark}
\newtheorem{remark}{Remark}
\newenvironment{tabnote}{\par\medskip\footnotesize\noindent\ignorespaces}{\par}

\newcommand{\tbl}[2]{\caption{#1}\centering\smallskip
  \begin{tabular}{@{}c@{}}\toprule #2\\ \bottomrule\end{tabular}}
\newcommand{\AIC}{\text{AIC}}
\newcommand{\VAR}{\text{VAR}}
\newcommand{\RSS}{\text{RSS}}
\newcommand{\T}{{\mathrm{\scriptscriptstyle T}}}
\newcommand{\pr}{\mathbb{P}}
\newcommand{\norm}[1]{\lVert #1\rVert}
\title{Shifted block bootstrap for Granger causality testing}
\author{Jules C. Street\thanks{Cardiff University Brain Research Imaging Centre, Cardiff University, \href{mailto:streetj1@cardiff.ac.uk}{\texttt{streetj1@cardiff.ac.uk}}}
  \and Adam M. Sykulski\thanks{Department of Mathematics, Imperial College London}}
\date{17 December 2026}

\begin{document}
\maketitle
\begin{abstract}
Existing tests for Granger causality are often sensitive to heavy tails and heteroscedasticity, or are reliant on a correctly specified parametric null model for non-causality, motivating the use of bootstrap and resampling methods. We introduce a novel moving block bootstrap test for Granger causality in bivariate stationary time series, where a temporal shift is applied to the hypothesized effect variable to break any Granger causal links, while leaving within-block dependencies intact to enforce a null of Granger non-causality. We prove the test is consistent under mild mixing assumptions, and asymptotically correctly sized for Gaussian vector autoregressive processes. Empirical studies demonstrate robustness on a range of synthetic and real-world data.

\medskip\noindent\emph{Some key words:} Bootstrap; Granger causality; Hypothesis test; Time series.
\end{abstract}

\section{Introduction}

Inferring Granger causality from time series data remains an active area of research, with applications in econometrics, neuroscience and climate science among others \citep{Shojaie2021,Tank2019}. \cite{Granger1969} proposed a bivariate $F$-test whereby the presence of Granger causality is determined by whether the variance of the error of a linear forecast of future values of one variable decreases given information on current or past values of a second variable under a stationary vector autoregressive (\VAR) framework. This definition has been extended to non-linear tests \citep{Hiemstra1994,Shojaie2021}, though Granger's original test is often the best choice on empirical data; see e.g., \cite{Gewekeetal1983}. These tests, however, assume Gaussian errors and can exhibit inflated size when heavy tails are present. \citet[Appendix D]{Lutkepohl2005} suggests that under a stationary \VAR\ framework it is often beneficial to consider a non-parametric resampling method such as a moving block or residual based bootstrap when there is risk of misspecification, and concordantly, bootstrap tests are gaining popularity in the field of Granger causal discovery \citep{Miwakeichi2023}, including in the frequency domain \citep{Farne2022}. Bootstrap tests, however, typically lack features for breaking the underlying causal structure of the data, leading to underpowered tests \citep{Miwakeichi2023}.

Motivated by these shortcomings, this paper proposes a simple and novel moving block bootstrap procedure where a temporal shift is first applied to the hypothesized effect variable. This ensures the null hypothesis distribution is reconstructed by a procedure which preserves univariate autocorrelation (through the moving blocks) whilst breaking any causal links present in the data (through the time shifting). The notion of applying a temporal shift to break causal links has appeared before in the predictive causality literature, known as time-shifted surrogates \citep[see e.g.,][]{Diks2017}, though this method is fundamentally different in that it applies randomization through varying the shift parameter, rather than resampling the series using the moving block bootstrap as we propose here. 

While the notion of time-shifting an effect variable is straightforward, the central contribution of this paper is to provide theoretical guarantees of our novel bootstrap procedure under both the null and alternative hypotheses under relatively mild assumptions of $\alpha$-mixing. Specifically, 
using the Granger $F$-statistic proposed by \cite{Granger1969} as our test statistic, we establish conditions in which this test is valid under a desired significance level, and propose a finite sample correction to recentre the bootstrap to increase power by avoiding an overly conservative test from sampling error. We apply our procedure to both synthetic data and a real-world causal system of river flow and precipitation data. Our test demonstrates effective size control and high power under a Gaussian vector autoregressive framework and performs robustly under misspecification.

\section{Preliminaries}

\subsection{Notation and mixing results}
\label{subsec:notation}

 We refer to $(x_t, y_t)_{t=1}^{n}$ as a realization of length $n \in \mathbb{N}$ of a stochastic process $\{(X_t,Y_t)\}_{t\in \mathbb{Z}}$ with $(X_t,Y_t) \in \mathbb{R}^2$ and we use  $\nabla,\nabla^2$ to denote the gradient and Hessian with respect to a vector or matrix. Stationarity refers to strict stationarity. 
 
 Following from \citet[Equations 1,2]{Rosenblatt1956} and \citet[Definition 3.1]{Lahiri2003} we first define what it means for a process to be $\alpha$-mixing (equivalently, strong mixing).

\begin{definition}
\label{def:alphamixing}
    Let $\mathcal{A}$ and $\mathcal{B}$ be two $\sigma$-algebras defined on a common probability space. Define
\[ \alpha(\mathcal{A},\mathcal{B}) = \sup \{|\pr(A\cap B) - \pr(A)\pr(B)|:\,A\in \mathcal{A}, \,B\in \mathcal{B} \}.\]
Let $\{Z_{t}\}_{t\in \mathbb{Z}}$ be a sequence of random variables, $\mathcal{F}^b_a = \sigma(\{Z_i: a \leq i < b \}), -\infty \leq a \leq b \leq \infty$. Define
\[ \alpha(m) = \sup \{\alpha(\mathcal{F}^{k+1}_{-\infty},\mathcal{F}^\infty_{k+m+1}): k \in \mathbb{Z}\}, \ m \geq 1.\]
The process $\{Z_t \}_{t \in \mathbb{Z}}$ is called $\alpha$-mixing if $\alpha(m) \to 0$ as $m \to \infty$.
\end{definition}

\begin{lemma}[Davydov's inequality]
\label{lem:davydov}
 Let $\{Z_t\}_{t\in\mathbb{Z}} = \{X,Y\}$ be an $\alpha$-mixing stochastic process with $\mathcal{F}_{a}^b$ defined as in Definition~\ref{def:alphamixing}. Let $\xi$ be an $\mathcal{F}_{-\infty}^{t-m}$-measurable random variable and $\eta$ be an $\mathcal{F}_{t}^\infty$-measurable random variable for some $m \in \mathbb{N}$. Suppose $\xi$ has finite $p$th moments and $\eta$ has finite $q$th moments for some $p,q>1$ such that $1/p+1/q<1$ then,
 \[
 |\operatorname{Cov}(\xi,\eta)| \leq 12 \{\mathbb{E}(|\xi|^p)\}^{1/p} \{\mathbb{E}(|\eta|^q)\}^{1/q} (\alpha(m))^{1 - 1/p - 1/q}.
  \]
\end{lemma}
\begin{proof}
    See \citet[Eq 2.2]{Davydov1968}. 
\end{proof}

\begin{corollary}
\label{cor:covs}
Suppose $\{X,Y\}$ is $\alpha$-mixing and there exists some $p,q >1$ such that $X$ has finite $p$th moments and $Y$ has finite $q$th moments where $1/p+1/q<1$. Then from Lemma \ref{lem:davydov},
$
\operatorname{Cov}(X_t,Y_{t-S}) \to 0$ as $S \to \infty.
 $
\end{corollary}

We now introduce an analogue to the weak law of large numbers for $\alpha$-mixing variables.

\begin{lemma}
\label{lem:lln}
Let $\{X,Y\}$ be stationary and $\alpha$-mixing and denote $Z_t=(X_t,Y_t)$. Fix $k,p\in\mathbb N$, let $\varphi:\mathbb R^{2(k+1)}\to\mathbb R$ be measurable, and set
$U_t=\varphi(Z_{t-k},\dots,Z_t)$. If $\mathbb{E}(|U_t|^{q})<\infty$ for some $q>1$, then
$(n-p)^{-1}\sum_{t=p}^{n-1}U_t\overset{\pr}{\to}\ \mathbb{E}(U_t)$ as $n \to \infty.$
\end{lemma}

\begin{proof}
See \citet[Example 4 and Theorem 2]{Andrews1988}.
\end{proof}

\subsection{Granger causality} 
\label{subsec:defandass}
Using the approach of \citet[Section 3.2.1]{Lutkepohl2005}, we now define Granger causality.
\begin{definition}
\label{def:gc}
Let $\Omega_t$ be the set of all relevant information in the universe up to and including time $t$ and let $\Sigma_Y(k \mid \Omega_t)$ be the mean squared error of the $k$-step ahead linear forecast of $Y$ having observed $\Omega_t$. $X$ Granger causes $Y$, or $X \to Y$ as we will denote throughout, if
\[
\Sigma_Y(k \mid \Omega_t) < \Sigma_Y(k \mid \Omega_t \setminus \{X_s \mid s \leq t\}).
\]
\end{definition}
We denote the absence of Granger causality from $X$ to $Y$ as $X \not \to Y$. 

Throughout our analyses we will often assume that cross-dependencies contain a linear component. Many classical tests for Granger causality have this same constraint, and will often require the data generating process to follow a bivariate vector autoregressive (\VAR) model,
\begin{equation}
\label{eq:var}
    \begin{pmatrix}
        X_t \\ Y_t
    \end{pmatrix}= \begin{pmatrix}
        \mu_1 \\ \mu_2
    \end{pmatrix} + \sum_{i=1}^p \begin{pmatrix}
        \phi_{11,i} &\phi_{12,i} \\ \phi_{21,i} & \phi_{22,i}
    \end{pmatrix} \begin{pmatrix}
        X_{t-i} \\ Y_{t-i}
    \end{pmatrix} + \begin{pmatrix}
        \epsilon_t^X \\ \epsilon_t^Y
    \end{pmatrix},
\end{equation}
where $p < \infty$ and $\epsilon_t^X$ and $\epsilon_t^Y$ are white noise terms. It follows that when \eqref{eq:var} holds, $ X \not \to Y \iff \phi_{21,i} = 0,\, (i=1,\ldots,p)$ \citep[Corollary 2.2.1]{Lutkepohl2005}. 

The $F$-test proposed by \cite{Granger1969} relies on the $F$-statistic for testing Granger causality. 

\begin{definition}
\label{def:fstat}
Given an observation $(x_t,y_t)^n_{t=1}$ with a hypothesized (or known) maximum univariate or bivariate causal lag $p\in \mathbb{N}$, where $n>3p+1$, the $F$-statistic for testing $X \to Y$ is \citep[Equation 11.2.9]{Hamilton1994}
\[
F_{X\to Y}  = \frac{n-3p-1}{p}h,
\qquad
h=\frac{\RSS_0}{\RSS_1}-1,
\]
where $\RSS_0 = \sum_{t=p+1}^{n}\left(\hat{\epsilon}_t^{(0)}\right)^2$, $\RSS_1 = \sum_{t=p+1}^{n}\left(\hat{\epsilon}_t^{(1)}\right)^2$, with
\[\hat{\epsilon}_t^{(0)} = y_t -\hat{\mu}^{(0)}-\sum_{i=1}^p \hat{\phi}_{i}^{(0)}y_{t-i},\quad \hat{\epsilon}_t^{(1)} = y_t -\hat{\mu}^{(1)}-\sum_{i=1}^p \hat{\phi}_{i}^{(1)}y_{t-i}  -\sum_{j=1}^p\hat{\delta}_jx_{t-j}, \]
are the residual sum of squares found through ordinary least squares, that is minimizing
\begin{equation}
\label{eq:olsminimise}(\hat{\bm{\phi}},\hat\mu,\hat{\bm{\delta}})=\arg\min_{\bm{\phi},\mu, \bm{\delta}} \mathbb{E}\left\{\left(Y_{t+1} - \mu -\bm{\phi}^\T \bm{Y}_t - \bm{\delta}^\T \bm{X}_t\right)^2\right\}. 
\end{equation}
For $\hat{\epsilon}^{(0)}_t$ ($t=p+1,\ldots,n$), we have the constraint $\bm{\delta}=0$; these can be seen as the estimated residuals for the restricted model whereby we do not allow for $X \to Y$. In the literature the numerator is often given as $n' - 2p -1$ where $n' = n-p$.
\end{definition}
Underestimation of $p$ will result in potentially missing causal links of higher order, whilst overestimation will result in overfitting.

Under a stationary vector autoregressive model with a correctly specified lag $p$ and $\epsilon^X_t,\epsilon^Y_t$ jointly iid Gaussian for $t \in \mathbb{Z}$, we have that when $X$ does not Granger cause $Y$,  $F_{X\to Y}$ is approximately $F(p,n-3p-1)$-distributed for large $n$  \citep[Chapter 11]{Hamilton1994}, so we can construct the following hypothesis test:
\begin{equation}
\label{eq:hypotheses}
H_0:X\not \to Y, \quad H_1:X \to Y.
\end{equation}
It follows that under correct specification we reject the null hypothesis when the observed $F_{X \to Y}$ exceeds the $(1-\alpha)$ quantile of the $F(p,n-3p-1)$ distribution for some prespecified significance level $\alpha$. We refer to this as the $F$-test or asymptotic test proposed by \cite{Granger1969}. A drawback of this approach is that the constraints imposed can only be met approximately when considering real-world data, as Gaussianity, a correctly specified autoregressive lag, or homoscedasticity, are often considerably violated.

\subsection{Assumptions}
Throughout this paper we refer to the following set of assumptions:
\begin{enumerate}[label={[\textbf{A\arabic*}]}, ref={A\arabic*}]
    \item \label{assump:stationarity} The stochastic process $\{X,Y\}$ has zero mean and is stationary.
    \item \label{assump:mixing} $\{X,Y\}$ is $\alpha$-mixing with $\mathbb{E}(|X_t|^{2r}),\,\mathbb{E}(|Y_t|^{2r}),\, \sum_{k\ge 1}\alpha(k)^{1-2/r}< \infty$ for some $r > 2$.
    \item \label{assump:linearity} 
    If $X \to Y$, the Granger causal effect must have a non-zero linear projection.
    \item \label{assump:shiftnblock} $S,\,\ell \to \infty$ as $n \to \infty$ with $S\geq p,\,S = o(n)$ and $\ell = o(n^{1/2-\epsilon})$ for some $\epsilon \in (0,1/2)$.
    \item \label{assump:lah} The lag parameter $p<n$ is correctly specified and does not diverge to $\infty$.
    \item \label{assump:posdef} $\mathbb{E}\left\{ \begin{pmatrix}
        \bm Y_t^\T & \bm X_t^\T
    \end{pmatrix}^\T \begin{pmatrix}
        \bm Y_t^\T & \bm X_t^\T\end{pmatrix}\right\}$ is positive definite for $\bm X_t = (X_t,\dots,X_{t-p+1})^\T,\,\bm Y_t = (Y_t,\dots,Y_{t-p+1})^\T$.
\end{enumerate}

\section{Shifted block bootstrap for Granger causality}
\label{sec:smbb}

\subsection{Test outline}
\label{subsec:testoutline}

We propose a shifted overlapping moving block bootstrap test for Granger causality, which adapts an extremal structural causality test proposed recently by \cite{Yin2025}. Moving block bootstrap procedures are often utilized in time series to overcome the violation of the iid assumption necessary for the consistency of Efron's bootstrap \citep{Singh1981,Kunsch1989}. This allows serial dependence to be retained within resampled blocks, but applying the same blocks to each of the time series components retains causal structure present in the data. Therefore, to break any potential causal dependence, we propose a temporal shift is applied to the hypothesized effect variable, denoted as $Y$ unless otherwise specified.

\begin{figure}[htbp]
    \centering
    \includegraphics[width=1\linewidth]{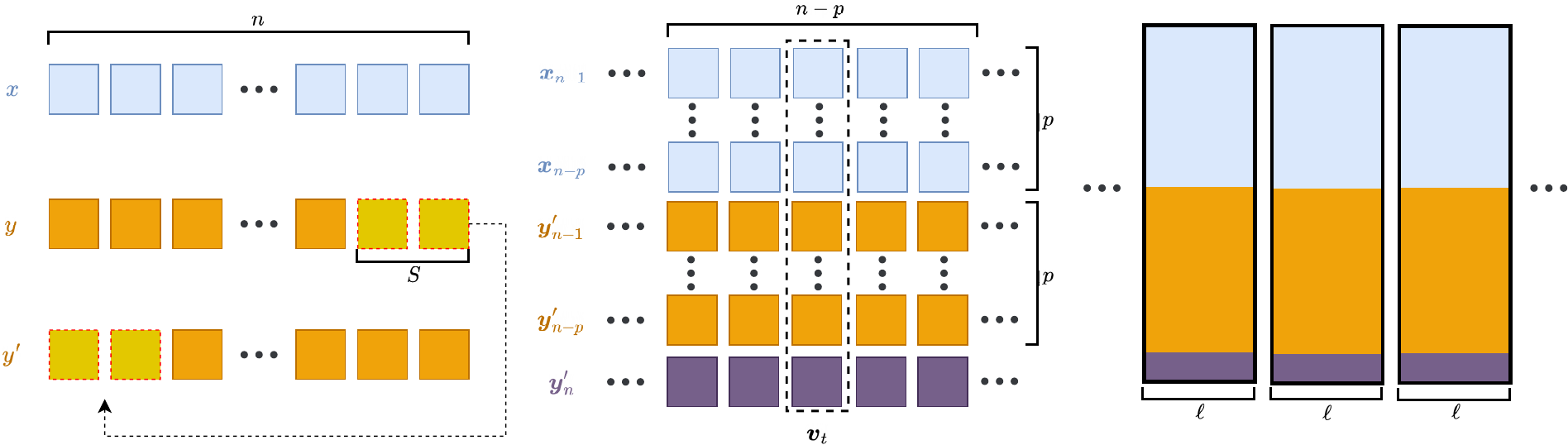}
    \caption{Diagram of shifted block bootstrap procedure, panels from left to right: (a) calculate $F_{X \to Y}$ from realization $(x_t,y_t)^n_{t=1}$ and form shifted effect series $y'$; (b) form regression rows $\{\bm v_t\}$; (c) take overlapping blocks of length $\ell$ of $\{\bm v_t\}$, draw with replacement and calculate bootstrap statistic on concatenated series $\{\bm V_t^*\}$.}
    \label{fig:smbbdiagram}
\end{figure}

Given a realization $(x_t,y_t)^{n}_{t=1}, \, n \in \mathbb{N}$ of a stationary bivariate time series $\{X,Y\}$, we construct a shifted effect variable $Y_t' = Y_{(t-S) \bmod n}$ (realized as $y'_t$), where $S \in \mathbb{N}$. We then test the hypotheses outlined in \eqref{eq:hypotheses} by calculating $F_{X \to Y}$ and resampling a bootstrap statistic on overlapping moving block bootstrap samples of regression rows of $(x_t,y'_t)$, pairing each response $y'_{t+1}$ with its lag-$p$ regressors from $x$ and $y'$, giving an empirical distribution of $F$-statistic values. From this, similarly to most resampling tests, we can calculate an empirical quantile and test the null hypothesis of Granger non-causality on the original $F_{X\to Y}$ value to a desired significance level. The pseudocode for the method is given in Algorithm \ref{algo:smbb}, with a diagrammatic illustration shown in Fig.~\ref{fig:smbbdiagram}.

Resampling regression rows rather than the observed series itself avoids non-convergence between bootstrap and sample moments caused by taking the $F$-statistic on points which cross over blocks, a common approach for regression-based bootstrap procedures, see the discussion of $M$-estimators by \citet[Section 4.3]{Lahiri2003} or the work of \citet{Hall1996}. We refer to this approach as the row bootstrap, and resampling on $\{x_t,y'_t\}_{t=1}^n$  directly as the series bootstrap. We provide more detail on the benefit of the row bootstrap approach in Section \ref{subsec:bootstrapclt} and Section \ref{subsec:biascorr}, as well as the inconsistency of performing the series bootstrap in this case. We also consider an adjustment of the bootstrap statistic; by calculating a sample causal coefficient we can enforce the null more effectively by subtracting this estimated causal effect from the response variable. We label this adjusted statistic $\tilde{F}^*_{X \to Y'}$, with detailed discussion given in Section \ref{subsec:adjf} and Section \ref{subsec:biascorr}.

\begin{algo}
\label{algo:smbb}
Shifted block bootstrap algorithm.\\
\textsc{Inputs:} Observed time series $x$ and $y$ of length $n$, estimated or known lag $p$, bootstrap repetitions $B$, shift $S$, block length $\ell$. \\
\textsc{Return:} $p$-value evaluating null hypothesis of Granger non-causality, $X\not \to Y$.
\begin{enumerate}[label=\arabic*., start=1, leftmargin=2.5em, itemsep=0.1em]
\vspace{-2mm}
    \item Compute a sample $F$-statistic $F_{X \to Y}$ using lag $p$.
    \item Construct the shifted series $y'_{t} = y_{(t-S)\bmod n}$.
    \item Form the $n-p$ regression rows:
    $\bm v_t=\left((\bm y'_t)^\T,\ \bm x_t^\T,\ y'_{t+1}\right)^\T \quad (t=p,\ldots,n-1).$
    \item Calculate the estimated causal coefficient $\hat{\bm\delta}$ by ordinary least squares regression on $\{\bm v_t\}_{t=p}^{n-1}$ and replace the response of each row by $\tilde y'_{t+1}=y'_{t+1}-\bm x_t^\T\hat{\bm\delta}$.
    \item For $i = 1$ to $B$:
    \begin{enumerate}[label=(\alph*), leftmargin=2.5em, itemsep=0.4em]
        \item Draw $\lceil (n-p)/\ell\rceil$ starting indices uniformly with replacement from $\{p,\ldots,n-\ell\}$, take the block of $\ell$ consecutive rows beginning at each, and join to form $\{\bm V^*_t\}$.
        \item Compute bootstrap $F$-statistic from $\{\bm V_t^*\}$.
    \end{enumerate}
    \item Calculate the $p$-value as the proportion of bootstrap replications for which the bootstrap $F$-statistic is greater than $F_{X \to Y}$.
    \vspace{-2mm}
\end{enumerate}
\end{algo}

\subsection{Sample moment convergence}
\label{subsec:crossmoments}
As a precursor to examining the asymptotic behaviour of our procedure, we demonstrate that the second moments on which the $F$-statistic is built are well-behaved, that is the sample moments of the shifted series will converge to their population moments. We denote our process as:
\[ \bm{Z}_t = \begin{pmatrix} \bm{Y}'_t \\ \bm{X}_t 
\end{pmatrix},\quad \bm{X}_t=\begin{pmatrix}
    X_t \\ X_{t-1} \\ \vdots \\ X_{t-p+1}
\end{pmatrix},\quad \bm Y'_t=\begin{pmatrix}
Y'_t \\ Y'_{t-1} \\ \vdots \\ Y'_{t-p+1} \end{pmatrix}.\]
We then define the regression rows as $\bm V_t=(\bm Z_t^\T,Y'_{t+1})^\T$ for $t\in\mathcal T=\{p,\dots,n-1\}.$
\begin{lemma}
\label{lem:precrossmoments}
The relevant moments for constructing the $F$-statistic can be expressed as functions of $\bm V_t$
\[
g(\bm V_t) = \left(\bm Y_t'(\bm Y_t')^{\T},\ \bm X_t\bm X_t^\T,\ \bm X_t(\bm Y_t')^\T,\ \bm Y_t'\,Y_{t+1}',\ \bm X_t\,Y_{t+1}',\ (Y_{t+1}')^2\right),
\]
such that we may define the population second moments as
\[\bm{\Gamma}_{XY'} = \left({{\bm\Sigma}}_{Y'Y'},{{\bm\Sigma}}_{XX},{{\bm\Sigma}}_{XY'},{{\bm s}}_{Y'},{{\bm s}}_{XY'}, \sigma^2_{Y'}\right) = \mathbb{E}\left[g(\bm{V}_t)\right],\]
and their sample equivalents as
\[
\hat{\bm{\Gamma}}_{XY'} = \left(\hat{{\bm\Sigma}}_{Y'Y'},\hat{{\bm\Sigma}}_{XX},\hat{{\bm\Sigma}}_{XY'},\hat{{\bm s}}_{Y'},\hat{{\bm s}}_{XY'}, \hat{\sigma}^2_{Y'}\right) = \frac{1}{n-p}\sum_{t\in\mathcal{T}} g(\bm{v}_t),
\]
where
\[\hat{\bm{\Sigma}}_{Y'Y'}
=
\frac{1}{n-p}
\sum_{t=p}^{n-1}
\bm{y}'_t (\bm{y}'_t)^\T,\, \hat{\bm{\Sigma}}_{XX}=
\frac{1}{n-p}
\sum_{t=p}^{n-1}
\bm{x}_t (\bm{x}_t)^\T, \,
\hat{\bm{\Sigma}}_{XY'}
=
\frac{1}{n-p}
\sum_{t=p}^{n-1}
\bm{x}_t (\bm{y}'_t)^\T,
\]
\[
\hat{\bm{s}}_{Y'}
=
\frac{1}{n-p}
\sum_{t=p}^{n-1}
\bm{y}'_t \, y'_{t+1}, \,
\hat{\bm{s}}_{XY'}
=
\frac{1}{n-p}
\sum_{t=p}^{n-1}
\bm{x}_t \, y'_{t+1}, \, \hat{\sigma}^2_{Y'}
=
\frac{1}{n-p}
\sum_{t=p}^{n-1}
(y'_{t+1})^2.\]
\end{lemma}
\begin{proof}
The result follows from minimizing \eqref{eq:olsminimise}, see Section \ref{subsec:proofprecross} for a full proof.
\end{proof}

We now define the bootstrap moments. Let $\ell$ denote the block length and let $b=\lceil (n-p)/\ell\rceil$ be the number of resampled
blocks with their starting indices labelled $I_1,\dots,I_b$ drawn from $\{p,\dots,n-\ell\}$ with replacement. Joining the blocks $(\bm v_{I_k},\dots,\bm v_{I_k+\ell-1})$ for $k=1,\dots,b$ and truncating to $n-p$ rows, we obtain the bootstrap series $\{\bm V^*_t\}_{t\in\mathcal T}$, and we define
\[
\hat{\bm{\Gamma}}^*_{XY'} =\left(\hat{{\bm\Sigma}}^*_{Y'Y'},\hat{{\bm\Sigma}}_{XX}^*,\hat{{\bm\Sigma}}_{XY'}^*,\hat{{\bm s}}_{Y'}^*,\hat{{\bm s}}_{XY'}^*,\hat{\sigma}^{2*}_{Y'}\right) = \frac{1}{n-p}\sum_{t\in\mathcal{T}} g(\bm{V}^*_t).
\]
\begin{remark}
   Each $\bm{V}_t$ is a measurable function of $\{(X_s,Y'_s)\}_{s=t-p+1}^{t+1}$, so $g(\bm V_t)$ and $g(\bm V_{t+k})$ depend on time points at least $k-p-1$ apart. Therefore, $\{g(\bm V_t )\}$ is stationary and $\alpha$-mixing with $\alpha_g(k) \leq \alpha(k-p-1)$ for $k > p+1$.
\end{remark}
We first demonstrate that the shifted sample cross-moments will converge in probability to zero, whilst the within-chain moments converge to their unshifted population equivalents. We also demonstrate that the estimated causal coefficient will converge in probability to zero. 
\begin{lemma}
\label{lem:crossmoments}
Let $\{X,Y\}$ be a stochastic process and suppose the assumptions \ref{assump:stationarity}--\ref{assump:posdef} hold. 
Recall the shifted series $Y'_t = Y_{(t-S)\bmod n}$. Let $\hat{\bm\delta}$ be as defined in Definition \ref{def:fstat} but for $Y'$ rather than $Y$. Then
\[
\left(\hat{{\bm\Sigma}}_{Y'Y'},\hat{{\bm\Sigma}}_{XX},\hat{{\bm\Sigma}}_{XY'},\hat{{\bm s}}_{Y'},\hat{{\bm s}}_{XY'},\hat{\sigma}^2_{Y'},\hat{\bm{\delta}}\right) \overset{\pr}{\to}\ (\lim_{n \to \infty}{\bm \Gamma}_{XY'},0)=\left(\bm \Sigma_{YY},\bm \Sigma_{XX},0,\bm{s}_{Y},0,\sigma^2_{Y},0 \right).
\]
\end{lemma}
\begin{proof}
We apply the law of large numbers for the marginal moments and apply Lemma \ref{lem:davydov}, Chebyshev's inequality and Corollary \ref{cor:covs} to show the summability of the covariances of the cross-moments as well as their convergence in probability to zero. See Section \ref{subsec:proofcrossmoments} for a full proof. 
\end{proof}
We also provide a rate for the sample cross-moments, an auxiliary result required for later proofs.
\begin{lemma}
\label{lem:rates}
Let \ref{assump:stationarity}--\ref{assump:posdef} hold. Then
$
\left\|\hat{\bm\Sigma}_{XY'}\right\|, \left\|\hat{\bm s}_{XY'}\right\|
= O_p(n^{-1/2}).
$
\end{lemma}
\begin{proof}
    The proof follows similar logic to the proof of Lemma \ref{lem:crossmoments}. See Section \ref{subsec:proofrates} for a full proof.
\end{proof}

\begin{remark}
    Throughout the proofs in this section, we assume the shifted series is stationary which, as defined, is not strictly true since there is a discontinuity at $S$ caused by the $\bmod n$ term. Stationarity is recovered by discarding $\{x_i,y'_i: i\leq S\}$, which since $S/n \to 0$, will represent a negligible portion of our series in the asymptotic case. In the finite sample case however, this may represent a significant loss of power, and we may prefer to assume that stationarity is approximately retained, as we do in our empirical studies later.
\end{remark}

\subsection{Bootstrap central limit theorem}
\label{subsec:bootstrapclt}
We now outline a central limit theorem analogue for the bootstrap moments. Let $\ell$ denote the block length for an overlapping moving block procedure and
\[
\pr^* = \pr\left(\cdot \mid \sigma(X_1,\dots,X_n,Y_1,\dots,Y_n)\right).
\]
Furthermore, let 
$
\Lambda_{XY'} = \sum_{k=-\infty}^{\infty}\operatorname{Cov}\left(g(\bm V_t),\,g(\bm V_{t+k})\right).
$
By \citet[Theorem 3.2]{Lahiri2003}, we have that
  \begin{equation}
  \label{eq:bootclt}
  n^{1/2}\left\{\hat{\bm\Gamma}^*_{XY'}-\mathbb{E}^*(\hat{\bm\Gamma}^*_{XY'})\right\}
  \overset{d}{\to}\mathcal N\left(0,\Lambda_{XY'}\right),
  \end{equation}
 with $\Lambda_{XY'}$ the same as the limiting variance of the sampling variation due to the first order asymptotic consistency of the standard moving block bootstrap (see \citet[Section 3]{Lahiri2003}). The centring in \eqref{eq:bootclt} is at the bootstrap mean rather than at the sample moments which is a weaker result than we require. It follows that if $n^{1/2}\norm{\mathbb{E}^*({\hat{\bm \Gamma}}^*_{XY'}) - \hat{\bm \Gamma}_{XY'}} = o_p(1),$
then we can replace $\mathbb{E}^*(\hat{\bm\Gamma}^*_{XY'})$ with $\hat{\bm \Gamma}_{XY'}$ in \eqref{eq:bootclt}, so we now verify this condition holds.

We consider $\hat{\bm{\Gamma}}_{XY'}$ element-wise. All elements
have the form $(n-p)^{-1}\sum_{t=p}^{n-1}u_t$, where $u_t$ is a product of two entries
of $(\bm X_t,\bm Y'_t,Y'_{t+1})$, therefore it is a function of a
window of width $p+1$. Hence, $\{u_t\}$ is stationary and $\alpha$-mixing with
$\mathbb{E}(|u_t|^q)<\infty$ for some $q>1$, so by Lemma \ref{lem:lln}
\begin{equation}
\label{eq:usq}
\frac{1}{
n-p}\sum_{t=p}^{n-1}u_t\overset{\pr}{\to} \mathbb{E}(U_t)<\infty.
\end{equation}

Denote $M=n-p-\ell+1$ and let $\bar u_i=\ell^{-1}\sum_{j=0}^{\ell-1}u_{i+j}$. Let $b=\lceil (n-p)/\ell\rceil$ be the number of resampled
blocks drawn with their starting indices labelled $I_1,\dots,I_b$. Each resample  contributes 
$b^{-1}\sum_{k=1}^{b}\bar u_{I_k}$, and $\mathbb{E}^*\left(b^{-1}\sum_{k=1}^b\bar u_{I_k}\right)=M^{-1}\sum_{i=p}^{n-\ell}\bar u_i,$
which by \eqref{eq:usq} differs from $(n-p)^{-1}\sum_t u_t$ at a rate of $O_p(\ell/n)$. Hence
\[
n^{1/2}\left\|\mathbb{E}^*(\hat{\bm\Gamma}^*_{XY'})-\hat{\bm\Gamma}_{XY'}\right\|
= O_p(\ell n^{-1/2}) = o_p(1),
\]
under \ref{assump:shiftnblock} uniformly over the coordinates of
$\hat{\bm\Gamma}_{XY'}$. By applying Slutsky's theorem to \eqref{eq:bootclt}, we have
\begin{equation}
    \label{eq:bootclt2}
n^{1/2}\left(\hat{\bm\Gamma}^*_{XY'}-\hat{\bm\Gamma}_{XY'}\right)
  \overset{d}{\to}\mathcal N\left(0,\Lambda_{XY'}\right).
\end{equation}

\begin{remark}
\label{rem:naive}
We can consider the failure of the series bootstrap, the case where the blocks are resampled from $\{x,y'\}$ directly and the regression rows $\{\bm V_t^*\}$ are formed from the resampled data.
Each $u_t$ is then built from a window of width $p+1$ of the resampled series, so a fraction $p/\ell$ of the sums draw their two factors from separate blocks. These factors are conditionally independent, so their contribution introduces an additional bias, such that
\[
\mathbb{E}^*\left(\hat{\bm\Gamma}^*_{XY'}\right)-\hat{\bm\Gamma}_{XY'}
= -\frac{p}{\ell}\,\hat{\bm\Gamma}_{XY'} + O_p(\ell/n).
\]
For the cross-moments $(\hat{\bm\Sigma}_{XY'},\hat{\bm s}_{XY'})$ this is inconsequential as they are of order $n^{-1/2}$ by Lemma \ref{lem:rates}, so the additional bias term is $O_p\{p/(\ell n^{1/2})\}$, which will be $o_p(1)$ when multiplied by $n^{1/2}$. The within-series coordinates $(\hat{\bm\Sigma}_{Y'Y'},\hat{\bm\Sigma}_{XX},\hat{\bm s}_{Y'},\hat{\sigma}^2_{Y'})$, however, will not (outside of degenerate cases) converge to zero with any $S$ and are $O_p(1)$, leaving the bias when multiplied by $n^{1/2}$ of an order of
$pn^{1/2}/\ell + \ell n^{-1/2}$. No $\ell$ can make this $o_p(1)$. The statement \eqref{eq:bootclt2} is therefore generally false when performing the series bootstrap, only holding for the cross-moment coordinates.
\end{remark}

\subsection{The test under Granger causality}
\label{subsec:underh1}

Under the alternative hypothesis where $X \to Y$ holds, we would ideally have the probability of rejection of the null hypothesis converging to 1 as $n$ increases. This is asymptotic pointwise consistency, as given by \citet[Definition 11.1.3]{Lehmann2005}
\[\lim_{n\to\infty}\pr \left(F_{X\to Y} > q_{1-\alpha}^* \mid H_1\right) = 1,\]
where $q^*_{1-\alpha} = \inf \{x \in \mathbb R: \pr^*(F^*_{X\to Y'}\leq x) \geq 1-\alpha \}$ is the $(1-\alpha)$ bootstrap quantile for some $\alpha \in (0,1)$, for a bootstrap $F$-statistic $F^*_{X \to Y'}$.

To prove this for the shifted block bootstrap, we first show that $F_{X \to Y}$ diverges with $n$, which is a necessary condition for proving asymptotic pointwise consistency for our test.
\begin{lemma} Suppose we have a realization of length $n$ of $\{X,Y\}$, where $H_1:X \to Y$ holds. Furthermore, suppose the assumptions \ref{assump:stationarity}--\ref{assump:posdef} hold. For fixed lag $p$, and any $k \in \mathbb{R}$, we have
\[\lim_{n\to\infty}\pr(F_{X\to Y} > k )=1.\]
\label{lem:fstatunderh1}
\end{lemma}
\begin{proof}
   We extend Definition \ref{def:fstat} to define $F_{X\to Y}$ as a function of both $n$ and the sample second moments
   \[
   F_{X\to Y} =\dfrac{n-3p-1}{p}\,h(\hat{\bm\Gamma}_{XY}),
\]
 where $h(\bm\Gamma)=\RSS_0(\bm\Gamma)/
\RSS_1(\bm\Gamma)-1$. Under $H_1$, we have $h(\bm{\Gamma}_{XY})> 0$ by Definition \ref{def:gc}. From Lemma \ref{lem:lln} we have $\hat{\bm{\Gamma}}_{XY} \overset{\pr}{\to} \bm{\Gamma}_{XY}$.

    Since $h$ is continuous, the continuous mapping theorem gives $h(\hat {\bm{\Gamma}}_{XY}) \overset{\pr}{\to} h(\bm{\Gamma}_{XY})>0$. Because $(n-3p-1)/p \to \infty$ as $n \to \infty$,
    \[\dfrac{p}{n-3p-1} F_{X \to Y} =h(\hat{\bm\Gamma}_{XY}) \overset{\pr}{\to} h(\bm\Gamma_{XY}) >0 \implies F_{X\to Y} \overset{\pr}{\to} \infty.\]

    That is, for any $k \in \mathbb R$: $\pr(F_{X\to Y}>k \mid H_1) \to 1.$
\end{proof}

We can show the non-divergence of our bootstrap statistic, and by extension, the bootstrap quantile which we will be testing $F_{X \to Y}$ against. We show this is sufficient for asymptotic pointwise consistency.
\begin{theorem}
\label{theorem:consistency}
Suppose we have a realization of length $n$ of $\{X,Y\}$, where $H_1:X \to Y$ holds. Furthermore, suppose the assumptions \ref{assump:stationarity}--\ref{assump:posdef} hold.
Then, the shifted block bootstrap test is asymptotically pointwise consistent for $\alpha \in(0,1),$ that is
\[\lim_{n \to \infty}\pr(F_{X\to Y} > q_{1-\alpha}^* \mid H_1) = 1. \]
\end{theorem}
\begin{proof}

Let $\hat{\bm{\Gamma}}_{XY'} - {\bm{\Gamma}}_{XY'} = \Delta_{{XY'}}$ and $\hat{\bm{\Gamma}}_{XY'}^* - \hat{{\bm{\Gamma}}}_{XY'} = \Delta_{{XY'}}^*$. By \eqref{eq:bootclt2}, we have
\[n^{1/2}(\hat{\bm{\Gamma}}^*_{XY'}-\hat{\bm{\Gamma}}_{XY'} )\overset{d}{\to} \mathcal N(0,\Lambda_{XY'}) \implies \Delta_{XY'}^*=O_p(n^{-1/2}).\]

 Since each coordinate of $\hat{\bm{\Gamma}}_{XY'}$ is a sum of the product of random variables from a stationary $\alpha$-mixing process with the summability assumption \ref{assump:mixing}, we can invoke the central limit theorem (see \citet[Theorem 1.7]{Ibragimov1962}), giving us
 \begin{equation}
 \label{eq:sampleclt}
     n^{1/2}\Delta_{XY'} \overset{d}{\to} \mathcal{N}(0,\Lambda_{XY'}) \implies \Delta_{XY'} = O_p(n^{-1/2}).
     \end{equation}

We can calculate the following second order Taylor expansion
\begin{equation}
\label{eq:taylorboot}
h(\hat{\bm{\Gamma}}^*_{XY'}) = h(\hat{\bm{\Gamma}}_{XY'}) + \nabla h(\hat{\bm{\Gamma}}_{XY'})^\T \Delta_{XY'}^* + \dfrac{1}{2} \Delta_{XY'}^{*\T} H' \Delta_{XY'}^* + o_p\left(\norm{ \Delta_{XY'}^*}^2\right),
\end{equation}
where $H' = \nabla^2h(\hat{\bm{\Gamma}}_{XY'})$. We have $h(\bm{\Gamma}_{XY'}) =0$ for large $n$, since the shift forces $\bm \delta =0$. Since $h$ is non-negative, this is a minimizer, so $\nabla h(\bm{\Gamma}_{XY'}) =0$ also holds.

Now we must calculate the order of growth of $h(\hat{\bm{\Gamma}}_{XY'})$ and $\nabla h(\hat{\bm{\Gamma}}_{XY'})$. By a first order Taylor expansion
\[
\nabla h(\hat{\bm{\Gamma}}_{XY'}) =  \underbrace{\nabla h(\bm{\Gamma}_{XY'})}_{0} + \underbrace{H \Delta_{XY'}}_{O_p(n^{-1/2})} +  \underbrace{o_p\left(\norm{ \Delta_{XY'}}\right)}_{o_p(n^{-1/2})}  = O_p(n^{-1/2}),
\]
where $H = \nabla^2h(\bm{\Gamma}_{XY'})$.

Similarly, through a second order Taylor expansion we find
\begin{equation}
    \label{eq:hrate}
h(\hat{\bm{\Gamma}}_{XY'}) = \dfrac{1}{2} \Delta_{XY'}^\T H \Delta_{XY'} + o_p(1/n) = O_p(1/n).
\end{equation}

From \eqref{eq:taylorboot}, this gives us
\[h(\hat{\bm{\Gamma}}^*_{XY'}) = O_p(1/n) + O_p(n^{-1/2})O_p(n^{-1/2}) + O_p(n^{-1/2})O_p(n^{-1/2}) + o_p(1/n) = O_p(1/n).\]

We therefore have
\begin{equation}
\label{eq:fstardefin}
F^*_{X\to Y'} = \dfrac{n-3p-1}{p}h(\hat{\bm{\Gamma}}^*_{XY'}) = O_p(1).\end{equation}

Since $F^*_{X \to Y'}$ is bounded, it follows that any empirical quantile will be too, so we have $q^*_{1-\alpha} \in \mathbb R$.

The theorem's stated result follows from Lemma \ref{lem:fstatunderh1}.
\end{proof}

\subsection{The test under Granger non-causality}
\label{subsec:underh0}

We draw again on the work of \cite{Lehmann2005} to give a notion of idealized performance under the null hypothesis of $X \not \to Y$, where the probability of rejection remains less than or equal to a prespecified $\alpha \in (0,1)$ asymptotically, that is
 \begin{equation}
\label{eq:levelalpha}
 \limsup_{n\to\infty}\pr\left(F_{X\to Y} > q_{1-\alpha}^* \mid H_0\right) \le \alpha.
 \end{equation}
A test satisfying this condition is asymptotic pointwise level-$\alpha$ \citep[Definition 11.1.1]{Lehmann2005}.

 Our methodology forces the correlation between $X$ and $Y'$ to asymptotically decay as $n \to \infty$, so if cross-dependencies in the form of instantaneous correlation or reverse Granger causation are present (which can occur even under $X \not \to Y$), it is not necessarily true that we are reconstructing the distribution of $F_{X \to Y}$, and in some cases the bootstrap statistic may be underdispersed, leading \eqref{eq:levelalpha} to not hold in general. 

 To proceed, we consider the case in which the $F$-statistic is asymptotically invariant of the dependence structure of $\{X,Y\}$, when conditioning on $X \not \to Y$. The basis of the classical asymptotic $F$-test posited by \cite{Granger1969} is the fact that the limit of $F_{X \to Y}$ has a known parametrized distribution under the correctly specified Gaussian $\VAR(p)$ data generating process for $\{X,Y\}$, as the following lemma establishes.

 \begin{lemma}
     \label{lem:pivotal}
Let $\{X,Y\}$ follow a stationary \VAR$(p)$ process as in \eqref{eq:var} and suppose $\phi_{21,i}=0$ ($i=1,\ldots,p$), as well as
\[\begin{pmatrix}\epsilon_t^X \\ \epsilon_t^Y\end{pmatrix} \overset{\mathrm{iid}}{\sim} \mathcal N( 0, \Sigma_\epsilon), \quad \Sigma_\epsilon = \begin{pmatrix}\sigma_X^2 & \sigma_{XY}\\ \sigma_{XY} & \sigma_Y^2\end{pmatrix}, \quad t \in \mathbb Z,\]
then
\[
    F_{X \to Y} \overset{d}{\to} \chi_p^2/p \quad (n \to \infty).
\]
\end{lemma}
 \begin{proof}
 See \citet[Section 3.6.1]{Lutkepohl2005}.
 \end{proof}
 
We now derive the limiting law of the bootstrap statistic under this specification, allowing us to quantify the rejection rate under the null hypothesis for this time series specification. For the following statements, let $F^*_{X \to Y'}$ be defined as in \eqref{eq:fstardefin}. 

\begin{lemma}
\label{lem:bootfstath0}
 Let $\{X,Y\}$ follow the Gaussian $\VAR(p)$ specification as detailed in Lemma \ref{lem:pivotal}. Furthermore, let the assumptions \ref{assump:stationarity}--\ref{assump:posdef} hold. Then
\begin{equation}
    \label{eq:fstarlim}
    F^*_{X \to Y'} \overset{d}{\to}2\chi_p^2/p.
\end{equation}
\end{lemma}
\begin{proof}
    A Taylor expansion shows that the bootstrap statistic contains the sum of two asymptotically independent errors, the sampling error and the bootstrap error, so the bootstrap statistic is overly dispersed. See Section \ref{subsec:proofbootfstath0} for a full proof.
\end{proof}
 We now prove that our procedure is an asymptotic pointwise level-$\alpha$ test for this specification.

\begin{theorem}
\label{theorem:h0}
    Let $\{X,Y\}$ follow the Gaussian $\VAR(p)$ specification as detailed in Lemma \ref{lem:pivotal}. Furthermore, let the assumptions \ref{assump:stationarity}--\ref{assump:posdef} hold. Then the shifted block bootstrap test with the bootstrap statistic $F^*_{X \to Y'}$ is asymptotic pointwise level-$\alpha$, equivalently, \eqref{eq:levelalpha} holds.
\end{theorem}
\begin{proof}
    By Lemma \ref{lem:pivotal}, we have that $F_{X\to Y} \overset{d}{\to}\chi_p^2/p$. Since a scaled $\chi_p^2$ is continuous, its $(1-\alpha)$-quantile $q_{1-\alpha}\in(0,\infty)$ is well defined for any $\alpha \in (0,1)$. By Lemma \ref{lem:bootfstath0}, $F^*_{X \to Y'} \overset{d}{\to}2\chi^2_p/p$.

 As in the proof of Theorem \ref{theorem:consistency}, moving block bootstrap consistency gives us that the bootstrap sample quantile will approach the sample quantile, and the weak law of large numbers gives us that this will approach the real quantile as $n \to \infty$. Since the distribution is continuous, by Slutsky's theorem we have $(F_{X\to Y},q^*_{1-\alpha})\overset{d}{\to}(\chi^2_p/p,2q_{1-\alpha})$, so by the continuous mapping theorem we have $\pr(F_{X \to Y} > q^*_{1-\alpha}\mid H_0) \to \pr(\chi^2_p/p>2q_{1-\alpha})$. Since $q_{1-\alpha}>0$, we have $2q_{1-\alpha}>q_{1-\alpha}$, so by monotonicity of the distribution function of $\chi^2_p/p$
    \[\pr(\chi^2_p/p>2q_{1-\alpha})<\pr(\chi^2_p/p>q_{1-\alpha}) = \alpha,\]
hence
\begin{equation}
\label{eq:conservative}
\limsup_{n \to \infty}\pr(F_{X\to Y} > q_{1-\alpha}^* \mid H_0) < \alpha,
\end{equation}
proving the desired result.
\end{proof}

In \eqref{eq:conservative} the test is strictly asymptotically conservative. While this is good for the Granger non-causality asymptotic case, leading to a higher correct inference rate than an adjusted test, there will be a power trade-off in finite sample cases. In the next subsection we explore a correction to $F^*_{X \to Y'}$ allowing the test to be correctly adjusted asymptotically by removing the sampling fluctuation causing the inflation in $F^*_{X \to Y'}$.

\subsection{Adjusted $F$-statistic}
\label{subsec:adjf}

Bootstrap methods often suffer from size distortion from centring on a sample statistic rather than the true population statistic \citep[Section 3.2]{Davidson1999,Hall1996}. While we show in Lemma \ref{lem:crossmoments} that our shift asymptotically forces correlation between $X$ and $Y'$ to zero, for any finite sample size $n$ there will be spurious correlation between the two. If we apply the procedure as we have described previously, the $h(\hat{\bm{\Gamma}}^*_{XY'})$ in the bootstrapped $F^*_{X \to Y'}$ will include $h(\hat{\bm{\Gamma}}_{XY'}) + \nabla h(\hat{\bm{\Gamma}}_{XY'})^\T\Delta_{XY'}^*$ as can be seen directly from \eqref{eq:taylorboot}. In the $F_{X\to Y}$ case these act on the population $\bm\Gamma_{XY}$ values where these terms will equal 0: see \eqref{eq:hrate}. These will represent an additional noise term of order $O_p(1/n)$ not present in the sample which will cause our quantiles to be over-conservative in the finite case. Since the $F$-statistic will multiply this bias by a factor of $n$, it will not disappear asymptotically and leaves the bootstrap distribution overdispersed. We can correct for this either on a data-level or when constructing the bootstrap. 

Under $\alpha$-mixing our shift forces $\hat{\bm \delta} \overset{\pr}{\to} 0$ on $\{X,Y'\}$ but the bootstrap will be centred on a finite sample where this convergence will not have occurred. The expectation for this coefficient under each bootstrap resample will be the same as the sampled value, which will not reflect the population value of $\bm \delta =0$.

Therefore, we propose estimating $\hat{\bm{\delta}}$ from $\bm v_t$ as shown in \eqref{eq:block2} and setting $\tilde{y}'_{t+1} = y'_{t+1} - \bm{x}_t^\T \hat{\bm{\delta}}$. Let $\hat{\bm \delta}^\dagger$ denote the ordinary least squares estimate of $\bm \delta$ obtained from $\hat{\bm{\Gamma}}_{X\tilde{Y}'}=(\hat{\bm{\Sigma}}_{Y'Y'},\allowbreak\hat{\bm{\Sigma}}_{XX},\allowbreak\hat{\bm{\Sigma}}_{XY'},\allowbreak\hat{\bm{s}}_{\tilde{Y}'},\allowbreak\hat{\bm{s}}_{X\tilde{Y}'},\allowbreak\hat{\sigma}^2_{\tilde{Y}'})$, which gives
\begin{equation}
\label{eq:deltadag}
\hat{\bm{\delta}}^\dagger=
\hat{\bm R}^{-1}
\left(
\hat{\bm{s}}_{X\tilde{Y}'} -\hat{\bm{\Sigma}}_{XY'}
\hat{\bm{\Sigma}}_{Y'Y'}^{-1}
\hat{\bm{s}}_{\tilde{Y}'}\right), \quad \hat{\bm R}
=
\hat{\bm{\Sigma}}_{XX}
-
\hat{\bm{\Sigma}}_{XY'}
\hat{\bm{\Sigma}}_{Y'Y'}^{-1}
\hat{\bm{\Sigma}}_{XY'}^\T,
\end{equation}
\begin{equation}
\label{eq:sxadj}
\hat{\bm{s}}_{X\tilde{Y}'}
=
\frac{1}{n-p}\sum_{t=p}^{n-1} \bm{x}_t\,\tilde{y}'_{t+1}
=
\frac{1}{n-p}\sum_{t=p}^{n-1} \bm{x}_t\Big(y'_{t+1} - \bm{x}_t^\T\hat{\bm\delta}\Big)
=
\hat{\bm{s}}_{XY'} - \hat{\bm\Sigma}_{XX}\,\hat{\bm\delta},
\end{equation}
\begin{equation}
\label{eq:syadj}
\hat{\bm{s}}_{\tilde{Y}'}
=
\frac{1}{n-p}\sum_{t=p}^{n-1} \bm{y}'_t\,\tilde{y}'_{t+1}
=
\frac{1}{n-p}\sum_{t=p}^{n-1} \bm{y}'_t\Big(y'_{t+1} - \bm{x}_t^\T\hat{\bm\delta}\Big)
=
\hat{\bm{s}}_{Y'} - \hat{\bm\Sigma}_{XY'}^\T\,\hat{\bm\delta}.
\end{equation}
Substituting \eqref{eq:sxadj} and \eqref{eq:syadj} into the bracket in \eqref{eq:deltadag}, and using \eqref{eq:block2} for the first bracketed term,
\[
\hat{\bm{s}}_{X\tilde{Y}'}
-
\hat{\bm{\Sigma}}_{XY'}
\hat{\bm{\Sigma}}_{Y'Y'}^{-1}
\hat{\bm{s}}_{\tilde{Y}'}
=
\underbrace{\Big(\hat{\bm{s}}_{XY'} - \hat{\bm\Sigma}_{XY'}\hat{\bm\Sigma}_{Y'Y'}^{-1}\hat{\bm{s}}_{Y'}\Big)}_{=\ \hat{\bm R} \,\hat{\bm\delta}}
\;-\;
\hat{\bm\Sigma}_{XX}\hat{\bm\delta}
\;+\;
\hat{\bm\Sigma}_{XY'}\hat{\bm\Sigma}_{Y'Y'}^{-1}\hat{\bm\Sigma}_{XY'}^\T\hat{\bm\delta}.
\]

All terms on the right-hand side cancel, leaving
\[
\hat{\bm{s}}_{X\tilde{Y}'}
-
\hat{\bm{\Sigma}}_{XY'}
\hat{\bm{\Sigma}}_{Y'Y'}^{-1}
\hat{\bm{s}}_{\tilde{Y}'}
=
0 \implies \hat{\bm{\delta}}^\dagger =0.
\]
This implies that $h(\hat{\bm{\Gamma}}_{X\tilde{Y}'})= 0$ as well as $\nabla h(\hat{\bm{\Gamma}}_{X\tilde{Y}'})=0$. We now show this adjustment can be performed on the statistic itself rather than the data for an asymptotically equivalent result.
\begin{proposition}
\label{prop:equiv}
    Under the shifted block bootstrap where the assumptions \ref{assump:stationarity}--\ref{assump:posdef} hold, the data-level correction for the adjusted $F$-statistic
    \begin{equation}
        \label{eq:adjdata}
        \dfrac{n-3p-1}{p}h(\hat{\bm{\Gamma}}_{X\tilde{Y}'}^*),
    \end{equation}
    is asymptotically equivalent to a statistic-level adjustment of the form
    \begin{equation}
    \label{eq:adjstat}
    \tilde{F}^*_{X\to Y'} =\frac{n-3p-1}{p}\Big[h(\hat{\bm\Gamma}^*_{XY'})-h(\hat{\bm\Gamma}_{XY'})
   -\nabla h(\hat{\bm\Gamma}_{XY'})^\T(\hat{\bm\Gamma}^*_{XY'}-\hat{\bm\Gamma}_{XY'})\Big].
\end{equation}
That is,
\begin{equation}
\label{eq:equivalence}
    \frac{n-3p-1}{p}h(\hat{\bm{\Gamma}}_{X\tilde{Y}'}^*) - \tilde{F}^*_{X\to Y'} \overset{\pr}{\to} 0.
\end{equation}
\end{proposition}
\begin{proof}
See Section \ref{subsec:proofequiv}.
\end{proof}
Proposition \ref{prop:equiv} allows the statistic-level adjustment for theoretical results and the data-level adjustment for empirical implementation, with asymptotic equivalence. We now consider the asymptotic form of the statistic-level adjusted $\tilde{F}_{X\to Y'}^*$ to prove that our test is adapted to a size $\alpha$.

\begin{lemma}
    \label{lem:ftilde}
     Let $\{X,Y\}$ follow the Gaussian $\VAR(p)$ specification with $X \not \to Y$ as detailed in Lemma \ref{lem:pivotal}. Furthermore, let the assumptions \ref{assump:stationarity}--\ref{assump:posdef} hold. Then $
    \tilde{F}^*_{X \to Y'} \overset{d}{\to}\chi_p^2/p.$
\end{lemma}
\begin{proof}
    A Taylor expansion centred at the sample estimate demonstrates that the adjustment removes the sampling error, leaving only the bootstrap error which has the same dispersion as the sample statistic. See Section \ref{subsec:proofftilde} for a full proof.
\end{proof}

We can now provide a size control statement stronger than that of Theorem \ref{theorem:h0}. Let $\tilde{q}^*_{1-\alpha} = \inf \{x \in \mathbb{R}: \pr^*(\tilde{F}^*_{X\to Y'}\leq x)\geq 1-\alpha\}$ be the adjusted analogue to $q^*_{1-\alpha}$.

\begin{theorem}
\label{theorem:h0num2}
    Let $\{X,Y\}$ follow the Gaussian $\VAR(p)$ specification as detailed in Lemma \ref{lem:pivotal}. Furthermore, let the assumptions \ref{assump:stationarity}--\ref{assump:posdef} hold. Then the shifted block bootstrap test with the adjusted  bootstrap statistic $\tilde{F}^*_{X \to Y'}$ as defined in \eqref{eq:adjstat} is asymptotically exact at level $\alpha$ under $H_0$, that is
    \[\lim_{n \to \infty}\pr(F_{X \to Y}> \tilde{q}^*_{1-\alpha} \mid H_0) = \alpha.\]
\end{theorem}
\begin{proof}
The result follows from Lemma \ref{lem:pivotal} and Lemma \ref{lem:ftilde} using the same steps as the proof of Theorem \ref{theorem:h0}. See Section \ref{subsec:proofh0num2} for a full proof. 
\end{proof}

For completeness, we can also demonstrate that the asymptotic certainty of rejection under $H_1$ holds when using $\tilde{F}^*_{X \to Y'}$ as the bootstrap statistic.

\begin{theorem}
\label{theorem:consistencypart2}
Suppose we have a realization of length $n$ of $\{X,Y\}$, where $H_1: X \to Y$ holds. Furthermore, suppose the assumptions \ref{assump:stationarity}--\ref{assump:posdef} hold. 
Then, the shifted block bootstrap test using the adjusted $\tilde{F}^*_{X \to Y'}$ statistic is asymptotically pointwise consistent for $\alpha \in(0,1),$ that is
\[\lim_{n \to \infty}\pr(F_{X\to Y} > \tilde{q}_{1-\alpha}^* \mid H_1) = 1. \]
\end{theorem}
\begin{proof}
The same arguments of the proof of Theorem \ref{theorem:consistency} apply up to
\eqref{eq:taylorboot}, giving $\Delta_{XY'}=O_p(n^{-1/2})$, $\Delta^*_{XY'}=O_p(n^{-1/2})$ and $H'\overset{\pr}{\to} H$. However, from \eqref{eq:adjstat}, we subtract $(h(\hat{\bm\Gamma}_{XY'})
+\nabla h(\hat{\bm\Gamma}_{XY'})^\T\Delta^*_{XY'})$, which cancels the first two terms of \eqref{eq:taylorboot}, leaving
\[\tilde F^*_{X\to Y'}=\frac{n-3p-1}{p}\left[\frac12\Delta_{XY'}^{*\T}H'\Delta^*_{XY'}
+o_p\left(\|\Delta^*_{XY'}\|^2\right)\right]=O(n)O_p(1/n)=O_p(1).\]
Boundedness of $\tilde q^*_{1-\alpha}$ and the conclusion then follow exactly as in the proof of Theorem \ref{theorem:consistency}.
\end{proof}

\section{Simulations}
\label{sec:simulations}

\subsection{Bias corrections}
\label{subsec:biascorr}

Unless otherwise stated, we have used block length $\ell = \lfloor n^{14/29}\rfloor$, shift size $S = 100$, significance level $\alpha = 0.05$ and data is generated with standard Gaussian noise. The shift and block length values are further justified in our sensitivity analysis in Section \ref{subsec:extrasensitivityanalysis}. We refer to $\tilde{F}^*_{X \to Y'}$ defined in Section \ref{subsec:adjf} as the adjusted statistic and $F^*_{X \to Y'}$ as the unadjusted statistic. 

To motivate the adjusted $F$-statistic and the row bootstrap implementation of our method, we perform an empirical study. Firstly, we consider the benefits of using $\tilde{F}^*_{X\to Y'}$.

As a data generating process, we use a \VAR($p$) framework as outlined in \eqref{eq:var}, with $\mu_1 = \mu_2 = 0$, $\phi_{11,1}=\phi_{22,1} = 0.5$,  $\phi_{21,p} \in \{0.04,0.08,0.12,0.16\}$ and $p \in \{3,5,7\}$.
We use $n =1000$, $N = 500$ Monte Carlo resamples, $B = 200$ bootstrap repetitions, testing for $X$ Granger causing $Y$. 
\begin{figure}[tbp]
    \centering
    \includegraphics[width=1\linewidth]{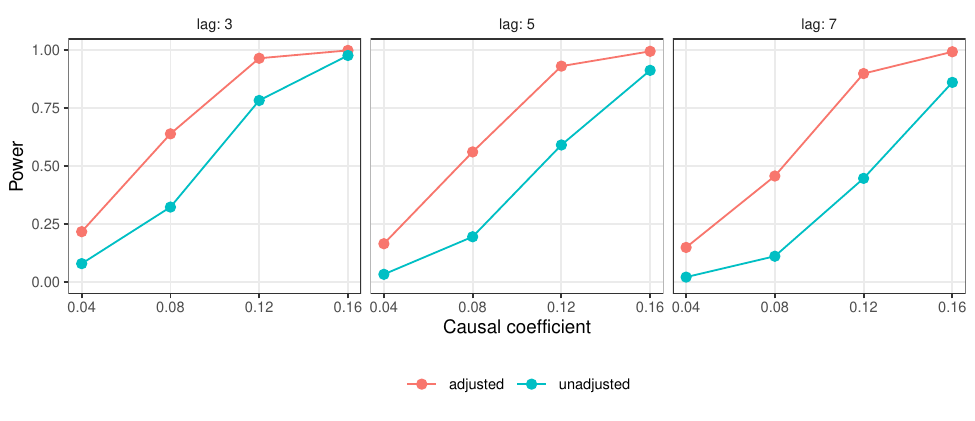}
    \caption{Power of the shifted block bootstrap test using $F^*_{X \to Y'}$ (unadjusted) and $\tilde{F}^*_{X\to Y'}$ (adjusted).}
    \label{fig:smbbpower}
\end{figure}

Figure~\ref{fig:smbbpower} illustrates the trade-off of the results of Theorems \ref{theorem:h0} and \ref{theorem:h0num2}, that is, since the unadjusted statistic provides us with an asymptotically undersized test, comparing it with the correctly sized adjusted statistic we observe a clear power disparity between the tests as a result of this reduced size. We find this result to be consistent for a range of lengths $n$ and $\alpha$-mixing models, with the exception of when $\ell < p$ where the blocks are not suitably sized to preserve the within-chain autocorrelation. An extended study is included in Section \ref{subsec:extrabiascorr}.

\begin{figure}[tbp]
    \centering
    \includegraphics[width=1\linewidth]{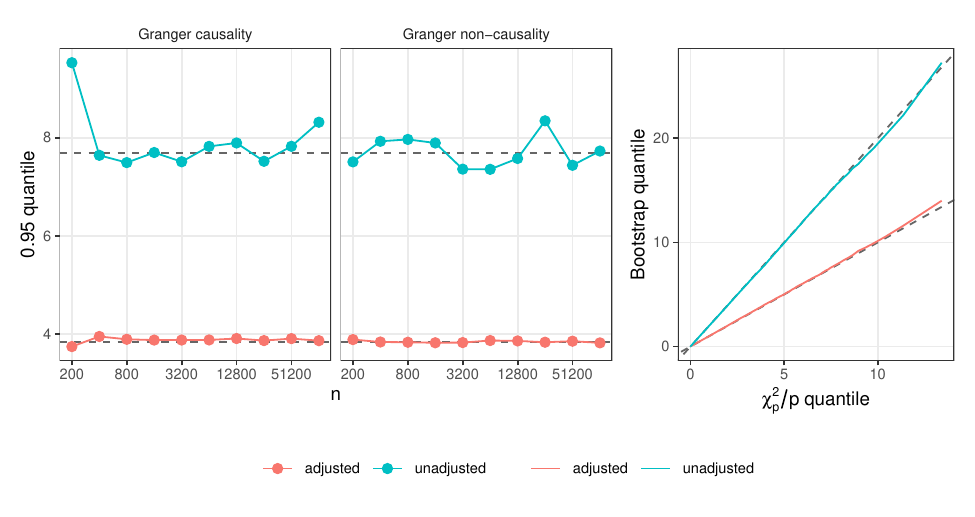}
    \caption{Left: Observed 0.95 quantiles for $\tilde{F}^*_{X \to Y'}$ and $F^*_{X \to Y'}$ under $X \to Y$ (first plot) and $X \not\to Y$ (second plot). Dashed lines represent theoretical 0.95 quantiles for $2\chi^2_p/p$ and $\chi^2_p/p$. Right: Quantile--quantile plot of $F^*_{X \to Y'}$ and $\tilde{F}^*_{X \to Y'}$ observed quantiles against theoretical $2\chi^2_p/p$ and $\chi^2_p/p$ quantiles respectively. Dashed line represents theoretical, solid line represents observed. Taken at $n = 51200$ under $X \to Y$.}  
    \label{fig:quantiles}
\end{figure}

We now examine the distributional results of Lemmas \ref{lem:bootfstath0} and \ref{lem:ftilde} empirically, comparing the bootstrap quantiles to the $\chi^2_p/p$ and $2\chi^2_p/p$ quantiles implied by the lemmas. Since tests of distributional equality such as the Kolmogorov--Smirnov test typically assume iid data, we elect to test the distributional convergence assumptions on a quantile basis. Figure~\ref{fig:quantiles} illustrates how the quantiles behave against their theoretical counterpart for large $n$. 

For this study, we fix $p=1$ and set $\phi_{21,1} =0.5$ and swap $X$ and $Y$ to simulate reverse causality under $H_0$ to illustrate that the asymptotic behaviour of the bootstrapped $F$-statistic is invariant to the presence of causality. We use the same $N,B,S$ and rule for $\ell$ as previously.
From Fig.~\ref{fig:quantiles}, we can observe more consistent convergence from the quantile of $\tilde{F}^*_{X\to Y'}$ than $F^*_{X \to Y'}$. Invariance to the presence or absence of Granger causality is clearly observed in both statistics, as expected. 
 
We now seek to provide empirical justification of our choice of implementing the row bootstrap as outlined in Section \ref{subsec:testoutline}, that is we illustrate the inconsistency of the series bootstrap approach (as discussed in Remark~\ref{rem:naive} in Section \ref{subsec:bootstrapclt}) particularly for high $p/\ell$. 

We consider an example where $n =1000,\,\ell = n^{1/3} = 10,\,p=7$, where $p/\ell$ is large, as well as a case where this bias is not considerable: $n =1000, \, \ell=\lfloor n^{14/29}\rfloor = 28, \,p=2$ where $p/\ell$ is far smaller. We use $B =200$ and $N = 500$ as before, using a $\VAR(3)$ process where $X \not \to Y$.
\begin{figure}[tbp]
    \centering
    \includegraphics[width=1\linewidth]{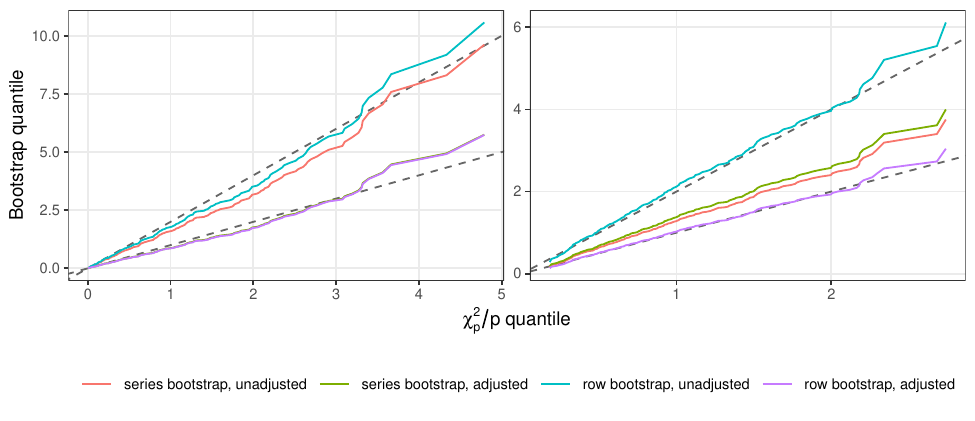}
    \caption{Quantile--quantile plots showing both the unadjusted and adjusted $F$-statistic under both the row and series bootstrap implementations of the shifted block bootstrap test for low and high $p/\ell$, left and right respectively. Dashed lines represent theoretical quantiles as in Fig.~\ref{fig:quantiles}. In the left panel, the series bootstrap and row bootstrap adjusted lines are almost perfectly overlaid.}
    \label{fig:designqq}
\end{figure}
From Fig.~\ref{fig:designqq}, we can observe the inconsistency of the series bootstrap in the case where $p/\ell$ is large, as well as the fact the two procedures resemble each other for small $p/\ell$, as expected (see Remark~\ref{rem:naive}). 

\subsection{Sensitivity analysis}
\label{subsec:sensitivity}

We include a brief discussion on our choices for the shift size $S$ and block length $\ell$. A grid search is included in Section \ref{subsec:extrasensitivityanalysis} for both hyperparameters to justify our statements. The optimal block length $\ell$ for a given series depends both on the length $n$ and the estimated or known autoregressive lag/order $p$ \citep[see e.g.,][]{Hall1995,Paparoditis2001}, but is largely not an essential hyperparameter to tune for the gain in performance. For a range of $p$, we observe little difference in the size control of the test under different block lengths. As long as $p<\ell<n^{1/2}$ holds, our test is largely robust to the specification of $\ell$. 

The results of Lemma \ref{lem:crossmoments} form the basis of many of our results, and importantly rely on $S \to \infty$. In simulations we observe  that the test performs well when $n >S \gg p$. For $S$ large enough such that the covariance between two products at lag $S$ is approximately zero, we observe little benefit in fine tuning or further increasing $S$ beyond this. 

\subsection{Comparison study}
\label{subsec:comparisonstudy}
To evaluate the empirical performance of our proposed Granger causality test, we perform a simulation study on synthetic data with a known causal structure. We compare the performance of our proposed shifted block bootstrap with established Granger causality tests from both classical and contemporary literature.
The tests we choose to use as benchmarks are the moving block bootstrap (with no time-shifting), the classical $F$-test, the Toda--Yamamoto test, the robust Wald test, and an autoregressive sieve test. 

The Toda--Yamamoto test \citep{Toda1995} provides an extension of the asymptotic test by allowing for non-stationary time series, as long as we are able to estimate the order of integration in the non-stationarity, whilst the robust Wald test uses the HC3 covariance matrix estimator developed by \cite{MacKinnon1985} but likewise relies on an asymptotic distribution. The autoregressive sieve bootstrap test \citep{Buhlmann1997} fits a univariate autoregressive model to the hypothesized effect variable, resamples the fitted residuals and calculates the empirical quantile at which the original statistic lies. We also include the moving block bootstrap with no time-shift, applying the same blocks to each of the time series components, to illustrate its inconsistency. For the autoregressive sieve, moving block bootstrap and $F$-test, we use the unadjusted $F$-statistic as our test statistic. Further description and pseudocode algorithms for all of these tests are given in Section \ref{subsec:comparisonalgorithms}.

We use a Monte Carlo sampling method, generating $N$ bivariate time series of length $n$ and calculate $P_j = N^{-1}\sum_{i=1}^N\mathbb{I}\{\pi_{i,j} < \alpha \}$, where $\pi_{i,j}$ is the $p$-value returned by test type $j$ on dataset $i$. $P_j$ can be regarded as either a true positive rate for test $j$ if Granger causality is present in the direction we are observing, or a false positive rate for test $j$ if Granger causality is not present.

Table \ref{tab:dgp} provides a brief outline of the models used in our study and we consider each model with both Gaussian and $t$-distributed noise (denoted as heavy-tailed), with exact specifications for the models and noise structures given in Section \ref{subsec:models}.

For our analyses we use $N = 5000$ Monte Carlo repetitions, $n=1000$ time series length for Models 1--5, $n = 100$ for Model 6, $B = 500$ bootstrap resamples, $\ell = \lfloor n^{14/29}\rfloor = 28$ block length, a shift parameter of $S = 4\ell$ and a significance level of $\alpha = 0.05$, other than Model 6 where we set $\ell = \min( \lfloor n^{14/29}\rfloor,\lfloor1.5w\rfloor)$, where $w$ is the estimated periodicity of the series. In each case, we estimate $p$ using \AIC. Following the recommendations of Section \ref{subsec:biascorr}, we perform the row bootstrap implementation of the shifted block bootstrap test where we resample on the regression rows $\{\bm v_t\}_{t=p}^{n-1}$ rather than $\{x_t,y'_t\}_{t=1}^n$ and we use $\tilde{F}^*_{X \to Y'}$ rather than $F^*_{X \to Y'}$ as our bootstrap statistic.

\begin{table}[htbp]
\tbl{Models used in Monte Carlo comparison study}
{\begin{tabular}{cccc}
Model & Structure & Causal mechanism & Causal direction \\
1 & White noise        & None        & None \\
2 & Marginal white noise        & Linear        & $X \to Y$ \\
3 & Vector autoregressive    & Linear        & $X \to Y$ \\
4 & Moving average & Non-linear     & $X \to Y$ \\
5 & GARCH      & Linear     & $X \to Y$ \\
6 & Oscillatory & Linear & $X \to Y$
\end{tabular}}
\label{tab:dgp}
\begin{tabnote}
GARCH, generalized autoregressive conditional heteroscedasticity.
\end{tabnote}
\end{table}

\begin{table}[tbp]
\small
\tbl{Rejection rates with Gaussian errors ($\alpha=0.05$)}
{\begin{tabular}{ccccccc}
Model & Shifted block bootstrap & MBB & $F$-test & R.Wald & AR sieve & TY \\ \midrule
\multicolumn{7}{l}{\textit{$X \to Y$}} \\
1 & 0.0776 & 0.0000 & 0.0710 & 0.0710 & \textbf{0.0692} & 0.0724 \\
2 & \textbf{0.5674} & 0.0000 & \textbf{0.5674} & 0.5666 & 0.5666 & \textbf{0.5674} \\
3 & 0.7272 & 0.0000 & \textbf{0.7306} & 0.7292 & 0.7260 & 0.6236 \\
4 & 0.5836 & 0.0000 & 0.5972 & 0.5926 & 0.5928 & \textbf{0.6058} \\
5 & \textbf{1.0000} & 0.1778 & \textbf{1.0000} & \textbf{1.0000} & \textbf{1.0000} & \textbf{1.0000} \\
6 & 0.9672 & 0.9514 & \textbf{0.9764} & 0.9704 & 0.9750 & 0.9748 \\[4pt] \midrule
\multicolumn{7}{l}{\textit{$Y \to X$}} \\
1 & 0.0858 & 0.0000 & \textbf{0.0784} & 0.0786 & 0.0790 & 0.0786 \\
2 & 0.0834 & 0.0000 & 0.0808 & 0.0800 & 0.0798 & \textbf{0.0790} \\
3 & 0.0744 & 0.0000 & 0.0696 & 0.0730 & 0.0700 & \textbf{0.0618} \\
4 & 0.0720 & 0.0000 & 0.0722 & 0.0720 & 0.0706 & \textbf{0.0638} \\
5 & 0.1002 & 0.0000 & 0.1060 & 0.0846 & 0.1018 & \textbf{0.0810} \\
6 & \textbf{0.0466} & 0.0168 & 0.0848 & 0.0910 & 0.0600 & 0.0724 \\
\end{tabular}}
\label{tab:rej_gauss}
\begin{tabnote}
MBB, moving block bootstrap; R.Wald, robust Wald test; AR, autoregressive; TY, Toda--Yamamoto test. Emboldened numbers represent the best test for a given direction of a given model, highest power for $H_1$ or closest to $\alpha$ for $H_0$. Monte Carlo standard error is at most $0.007$, and $0.003$ near $\alpha$.
\end{tabnote}
\end{table}
\begin{table}[tbp]
\small
\tbl{Rejection rates with heavy-tailed errors ($\alpha=0.05$)}
{\begin{tabular}{ccccccc}
Model & Shifted block bootstrap & MBB & $F$-test & R.Wald & AR sieve & TY \\ \midrule
\multicolumn{7}{l}{\textit{$X \to Y$}} \\
1 & 0.0946 & 0.0000 & 0.0682 & 0.0764 & \textbf{0.0670} & 0.0684 \\
2 & \textbf{0.9994} & 0.0014 & \textbf{0.9994} & 0.9986 & \textbf{0.9994} & \textbf{0.9994} \\
3 & \textbf{1.0000} & 0.0024 & 0.9998 & 0.9998 & 0.9998 & 0.9996 \\
4 & 0.9468 & 0.0000 & 0.9564 & 0.8680 & 0.9542 & \textbf{0.9572} \\
5 & 0.9760 & 0.0008 & \textbf{0.9850} & 0.9760 & 0.9844 & 0.9836 \\
6 & 0.9076 & 0.8864 & \textbf{0.9356} & 0.9258 & 0.9330 & 0.9342 \\
[4pt] \midrule
\multicolumn{7}{l}{\textit{$Y \to X$}} \\
1 & 0.0832 & 0.0000 & 0.0724 & \textbf{0.0584} & 0.0718 & 0.0702 \\
2 & 0.0606 & 0.0000 & 0.0630 & \textbf{0.0464} & 0.0600 & 0.0618 \\
3 & 0.0652 & 0.0000 & 0.0670 & \textbf{0.0442} & 0.0658 & 0.0616 \\
4 & 0.0624 & 0.0000 & 0.0736 & \textbf{0.0494} & 0.0704 & 0.0648 \\
5 & 0.0770 & 0.0000 & 0.0946 & \textbf{0.0514} & 0.0852 & 0.0842 \\
6 & \textbf{0.0542} & 0.0156 & 0.0936 & 0.0642 & 0.0682 & 0.0810 \\
\end{tabular}}
\label{tab:rej_heavy}
\begin{tabnote}
 MBB, moving block bootstrap; R.Wald, robust Wald test; AR, autoregressive; TY, Toda--Yamamoto test. Emboldened numbers represent the best test for a given direction of a given model, highest power for $H_1$ or closest to $\alpha$ for $H_0$. Monte Carlo standard error is at most $0.007$, and $0.003$ near $\alpha$.
\end{tabnote}
\end{table}

We can observe from Tables \ref{tab:rej_gauss} and \ref{tab:rej_heavy} the robustness of our test to a range of misspecifications. As a whole, the outputs of the $F$-test, autoregressive sieve and our proposed test resemble each other fairly closely, and on many models there are not significant differences in size or power, with many emboldened tests being within the Monte Carlo standard error of other tests. The $F$-statistic may impose a ceiling to possible improvements on size control in misspecified cases. The shifted block bootstrap outperforms the moving block bootstrap (with no time-shifting) in all instances, demonstrating the practical gains of time-shifting alongside the theoretical guarantees proved earlier.

\section{Application to precipitation and river flow}
\label{sec:empirical}
We consider river flow and precipitation data across the United Kingdom using the CAMELS-GB dataset arranged by \cite{Coxon2020}. The dataset is a collection of daily readings from 671 stations and their respective catchment areas spread largely uniformly across the UK, with readings starting on 30 September 1970 up until 30 September 2015. We only consider the absolute river flow volume and precipitation from the dataset, though many other catchment variables were collected. River flow is measured as mean absolute flow in cubic metres per second over a day and precipitation is measured in millimetres per day. 

Analysis of both river flow and precipitation from this data demonstrates evidence against the data being either Gaussian or log-Gaussian, with heavy tails present particularly in the river flow data and heteroscedasticity evident in both. The data is also non-stationary, with a strong annual seasonal pattern as we would expect, though augmented Dickey--Fuller testing suggests there are no other underlying non-stationary components. These distributional assumptions are largely corroborated by domain consensus \citep{Ryberg2020, Villalobos2019} and further detail on our analyses is given in Section \ref{sec:extraempirical}. We use dynamic harmonic regression differencing \citep{Young1999} to deseasonalize our data before applying our testing procedure.

While it is clear that precipitation should Granger cause river flow, that is precipitation is expected to contain unique predictive information about river flow, the validity of the null hypothesis that river flow does not Granger cause precipitation is unclear. While it is unlikely that river flow directly causes precipitation \citep[Section 2b]{Koutsoyiannis2022}, it is possible that there is a confounding effect through hidden variables giving river flow predictive information on precipitation. 

Our test is carried out with $\ell = \lfloor n^{14/29}\rfloor = 108$, $S = 1461$. We set $S$ to be a period of four years as the data exhibits slow mixing.
\begin{figure}[tbp]
    \centering
    \includegraphics[width=0.55\linewidth]{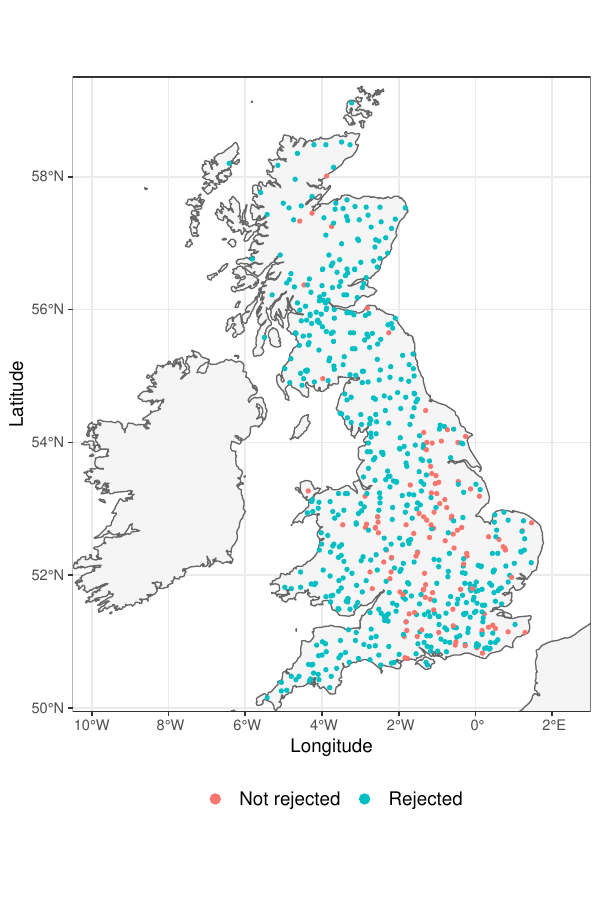}
    \vspace{-1cm}
    \caption{Locations of rejected stations under the null hypothesis of river flow does not Granger cause precipitation using the shifted block bootstrap test at $\alpha = 0.05$.}
    \label{fig:stationsmap}
\end{figure}
The null hypothesis that precipitation does not Granger cause river flow was rejected in every case, while the null hypothesis that river flow does not Granger cause precipitation was rejected in 561 out of the 671 stations at $\alpha = 0.05$, decreasing to 477 for $\alpha = 0.01$. These rejections decrease to 497 and 432 respectively when $S$ is decreased to 100. From Fig.~\ref{fig:stationsmap} we can observe a clustering of unrejected stations around the Midlands and the south of England, however domain expertise is required to uncover the underlying mechanism behind the spatial pattern of the rejections.

Applying this data to the comparison tests used in Section \ref{subsec:comparisonstudy}, we see the same uniform rejection of the null hypothesis that precipitation does not Granger cause river flow in every station, and similar results to our test for the null hypothesis that river flow does not Granger cause precipitation, with the robust Wald test rejecting 500 stations, the autoregressive sieve rejecting 571 stations, the Toda--Yamamoto rejecting 574 stations and the $F$-test rejecting 572 stations; all at $\alpha = 0.05$. 
\section{Discussion} \label{sec:discussion}
There are many natural extensions from the work detailed in this paper. Though we provide size control for a Gaussian $\VAR(p)$ setting, our simulation results indicate reasonable size control for a range of other models, and future work could potentially provide weaker conditions for this size control. However, the temporal shift's mechanism for breaking causal links is enforcing zero cross-covariance between hypothesized cause and effect, and in cases where the $F$-statistic is not invariant to the dependence structure of the data, it may not be possible to ensure size control. Throughout this paper, we consider only the $F$-statistic in our procedure, but this could be extended to other predictive causality methods such as transfer entropy \citep{Schreiber2000} for non-linear systems, or the HC3 covariance estimator \citep{MacKinnon1985} for heteroscedastic systems as was used in the robust Wald test in Section \ref{subsec:comparisonstudy}. Other logical extensions include a general multivariate test including confounding variables and adjustments for non-stationary data.

\section*{Acknowledgements}
We are grateful to Cathy Yin, who provided helpful discussions on the shifted block bootstrap from her work applying this to the causal tail coefficient in \cite{Yin2025}.

\bibliographystyle{biometrika}
\bibliography{paper-ref}

\clearpage
\appendix
\begin{bibunit}[biometrika]

\section{Source code for Section \ref{sec:simulations} and Section \ref{sec:empirical}}
 The simulations, real data analysis, and visualizations in Section \ref{sec:simulations} and Section \ref{sec:empirical} were produced in R, with source code available here: \url{https://github.com/julescharle/shiftedblockbootstrap}. The skeleton of the code was built from \cite{Yin2025}, available at: \url{https://github.com/icxmas/compound_causal_tail_coefficient}. Data used in Section \ref{sec:empirical} is available at: \url{https://doi.org/10.5285/8344e4f3-d2ea-44f5-8afa-86d2987543a9}.

\section{Proofs omitted from main body}
\subsection{Proof of Lemma~\ref{lem:precrossmoments} }
\label{subsec:proofprecross}
\begin{proof}
The least squares estimates constructed to form $F_{X\to Y'}$ will minimize
\[
    f(\bm{\beta}) = \mathbb{E}\left\{\left(Y'_{t+1} - \bm{\beta}^\T \bm{Z}_t\right)^2\right\},
\]
with respect to $\bm{\beta}$, where 
\[\bm{\beta} = \begin{pmatrix} \bm{\phi} \\ \bm{\delta} \end{pmatrix}, \quad \bm{Z}_t = \begin{pmatrix} \bm{Y}'_t \\ \bm{X}_t 
\end{pmatrix},\quad \bm{X}_t=\begin{pmatrix}
    X_t \\ X_{t-1} \\ \vdots \\ X_{t-p+1}
\end{pmatrix},\quad \bm Y'_t=\begin{pmatrix}
Y'_t \\ Y'_{t-1} \\ \vdots \\ Y'_{t-p+1} \end{pmatrix}.\]
Since $\bm{\beta}^\T \bm{Z}_t$ is scalar
\begin{equation}
\label{eq:olsexpansion}
f(\bm{\beta}) = \mathbb{E}\{(Y'_{t+1})^2\} - 2 \bm{\beta}^\T \mathbb{E}(\bm{Z}_t Y'_{t+1}) + \bm{\beta}^\T \mathbb{E}(\bm{Z}_t \bm{Z}_t^\T) \bm{\beta},
\end{equation}
\[\frac{\partial f(\bm{\beta})}{\partial \bm{\beta}} = -2 \mathbb{E}(\bm{Z}_t Y'_{t+1}) + 2 \mathbb{E}(\bm{Z}_t \bm{Z}_t^\T) \bm{\beta}.\]
Assuming invertibility of $\mathbb{E}(\bm{Z}_t \bm{Z}_t^\T)$ from assumption \ref{assump:posdef}, we can set the derivative to zero and solve for $\bm{\beta}$ to get
\[\bm{\beta} = \{ \mathbb{E}(\bm{Z}_t \bm{Z}_t^\T) \}^{-1} \mathbb{E}(\bm{Z}_t Y'_{t+1}).\]
Let us denote
\[\mathbb{E}(\bm{Z}_t \bm{Z}_t^\T) = \mathbb{E}\left\{ \begin{pmatrix} \bm{Y}'_t \\ \bm{X}_t \end{pmatrix} \begin{pmatrix} (\bm{Y}'_t)^\T & \bm{X}_t^\T \end{pmatrix} \right\} = \begin{pmatrix} \mathbb{E}\{\bm{Y}'_t (\bm{Y}'_t)^\T\} & \mathbb{E}(\bm{Y}'_t \bm{X}_t^\T) \\ \mathbb{E}\{\bm{X}_t (\bm{Y}'_t)^\T\} & \mathbb{E}(\bm{X}_t \bm{X}_t^\T) \end{pmatrix}  = \begin{pmatrix} \bm{\Sigma}_{Y'Y'} & \bm{\Sigma}_{XY'}^\T \\ \bm{\Sigma}_{XY'} & \bm{\Sigma}_{XX} \end{pmatrix},\]
and likewise
\[\mathbb{E}(\bm{Z}_t Y'_{t+1}) = \mathbb{E}\left\{ \begin{pmatrix} \bm{Y}'_t \\ \bm{X}_t \end{pmatrix} Y'_{t+1} \right\} = \begin{pmatrix} \mathbb{E}(\bm{Y}'_t Y'_{t+1}) \\ \mathbb{E}(\bm{X}_t Y'_{t+1}) \end{pmatrix} = \begin{pmatrix} \bm{s}_{Y'} \\ \bm{s}_{XY'} \end{pmatrix}.\]
The solution is therefore of the form
\begin{equation}
\label{eq:block1}
\begin{pmatrix} \bm{\phi} \\ \bm{\delta} \end{pmatrix} = \begin{pmatrix} \bm{\Sigma}_{Y'Y'} & \bm{\Sigma}_{XY'}^\T \\ \bm{\Sigma}_{XY'} & \bm{\Sigma}_{XX} \end{pmatrix}^{-1} \begin{pmatrix} \bm{s}_{Y'} \\ \bm{s}_{XY'} \end{pmatrix}. 
\end{equation}
It follows from \eqref{eq:olsexpansion} and \eqref{eq:block1} that the relevant population moments to the $F$-statistic are \[\bigl({{\bm\Sigma}}_{Y'Y'},{{\bm\Sigma}}_{XX},{{\bm\Sigma}}_{XY'},{{\bm s}}_{Y'},{{\bm s}}_{XY'}, \sigma^2_{Y'}\bigr),\]
with corresponding sample second moments as defined in the lemma statement.
\end{proof}

\subsection{Proof of Lemma~\ref{lem:crossmoments} }
\label{subsec:proofcrossmoments}
\begin{proof}
From Lemma \ref{lem:lln} and stationarity, we have directly \[(\hat{\bm{\Sigma}}_{Y'Y'},\hat{\bm{\Sigma}}_{XX},\hat{\bm{s}}_{Y'},\hat{\sigma}^2_{Y'}) \overset{\pr}{\to} ({\bm{\Sigma}}_{Y'Y'},{\bm{\Sigma}}_{XX},{\bm{s}}_{Y'},{\sigma}^2_{Y'})=({\bm{\Sigma}}_{YY},{\bm{\Sigma}}_{XX},{\bm{s}}_{Y},{\sigma}^2_{Y}).\]
As for the cross-products, we must invert the first matrix on the right hand side of \eqref{eq:block1}. The block matrix inversion formula for a matrix $\bm{M} = \begin{pmatrix}
    \bm{A} & \bm{B}\\
    \bm{C} & \bm{D}
\end{pmatrix}$ is
\[\bm{M}^{-1} = \begin{pmatrix} \bm{A}^{-1} + \bm{A}^{-1}\bm{B} \bm{R}^{-1} \bm{C} \bm{A}^{-1} & -\bm{A}^{-1}\bm{B} \bm{R}^{-1} \\ -\bm{R}^{-1} \bm{C} \bm{A}^{-1} & \bm{R}^{-1} \end{pmatrix},\qquad \bm{R} =  \bm{D} - \bm{C} \bm{A}^{-1} \bm{B}.\]
Setting $\bm{R} = \bm{\Sigma}_{XX} - \bm{\Sigma}_{XY'} \bm{\Sigma}_{Y'Y'}^{-1} \bm{\Sigma}_{XY'}^\T$ and substituting into (\ref{eq:block1})
\[\begin{pmatrix} \bm{\phi} \\ \bm{\delta} \end{pmatrix} = \begin{pmatrix} \left(\bm{\Sigma}_{Y'Y'}^{-1} + \bm{\Sigma}_{Y'Y'}^{-1}\bm{\Sigma}_{XY'}^\T \bm{R}^{-1} \bm{\Sigma}_{XY'} \bm{\Sigma}_{Y'Y'}^{-1}\right) \bm{s}_{Y'} - \bm{\Sigma}_{Y'Y'}^{-1}\bm{\Sigma}_{XY'}^\T \bm{R}^{-1} \bm{s}_{XY'} \\ -\bm{R}^{-1} \bm{\Sigma}_{XY'} \bm{\Sigma}_{Y'Y'}^{-1} \bm{s}_{Y'} + \bm{R}^{-1} \bm{s}_{XY'} \end{pmatrix}\]
\[ =\begin{pmatrix}
        \bm{\Sigma}_{Y'Y'}^{-1} \bm{s}_{Y'} - \bm{\Sigma}_{Y'Y'}^{-1}\bm{\Sigma}_{XY'}^\T \left[ \bm{R}^{-1} \bm{s}_{XY'} - \bm{R}^{-1} \bm{\Sigma}_{XY'} \bm{\Sigma}_{Y'Y'}^{-1} \bm{s}_{Y'} \right]\\
        \bm{R}^{-1} \left( \bm{s}_{XY'} - \bm{\Sigma}_{XY'} \bm{\Sigma}_{Y'Y'}^{-1} \bm{s}_{Y'} \right)
    \end{pmatrix},
\]
giving our sample estimates the form
\begin{equation}
\label{eq:block2}
\hat{\bm{\delta}}
=
\hat{\bm{R}}^{-1}
\left(
\hat{\bm{s}}_{XY'}
-
\hat{\bm{\Sigma}}_{XY'}
\hat{\bm{\Sigma}}_{Y'Y'}^{-1}
\hat{\bm{s}}_{Y'}
\right),\quad
\hat{\bm{\phi}}
=
\hat{\bm{\Sigma}}_{Y'Y'}^{-1}
\left(
\hat{\bm{s}}_{Y'}
-
\hat{\bm{\Sigma}}_{XY'}^\T\hat{\bm{\delta}}
\right),
\end{equation}
where $\hat{\bm{R}}$ is the sample equivalent of $\bm{R}$.

By Chebyshev's inequality we have, for each $i,j=1,\ldots,p$,
\begin{equation}
\label{eq:cheb}
    \pr\left\{ \bigl|(\hat{\bm{\Sigma}}_{XY'})_{ij} - \mathbb{E}(X_{t-i+1}Y'_{t-j+1})\bigr| > \epsilon \right\} \leq \frac{\operatorname{Var}\bigl((\hat{\bm{\Sigma}}_{XY'})_{ij}\bigr)}{\epsilon^2}.
    \end{equation}
Since the dimensions of $\hat{\bm{\Sigma}}_{XY'}$ are $p \times p$, where $p < \infty$, it suffices to show each element has a bounded variance. Consider
\[ \bigl(\hat{\bm{\Sigma}}_{XY'}\bigr)_{ij}
=
\frac{1}{n-p}\sum_{t=p}^{n-1} X_{t-i+1}\,Y'_{t-j+1}\quad (i,j=1,\ldots,p),\]
\[
\operatorname{Var}\bigl((\hat{\bm{\Sigma}}_{XY'})_{ij}\bigr)
= \frac{1}{(n-p)^{2}}\sum_{s=p}^{n-1}\sum_{t=p}^{n-1}
\operatorname{Cov}\bigl(X_{s-i+1}Y'_{s-j+1},\,X_{t-i+1}Y'_{t-j+1}\bigr),
\]
and by stationarity,
\[
\operatorname{Var}\bigl((\hat{\bm{\Sigma}}_{XY'})_{ij}\bigr)=\frac{1}{(n-p)^{2}}\sum_{|k|<(n-p)}((n-p)-|k|)\,
\operatorname{Cov}\bigl(X_{t-i+1}Y'_{t-j+1},\,X_{t+k-i+1}Y'_{t+k-j+1}\bigr),
\]
\[
\operatorname{Var}\bigl((\hat{\bm{\Sigma}}_{XY'})_{ij}\bigr)\le
\frac{1}{n-p}\sum_{|k|<(n-p)}
\bigl|\operatorname{Cov}\bigl(X_{t-i+1}Y'_{t-j+1},\,X_{t+k-i+1}Y'_{t+k-j+1}\bigr)\bigr|,
\]
\[
\operatorname{Var}\bigl((\hat{\bm{\Sigma}}_{XY'})_{ij}\bigr)\le\;
\frac{1}{n-p}\sum_{k=-\infty}^\infty
\bigl|\operatorname{Cov}\bigl(X_{t-i+1}Y'_{t-j+1},\,X_{t+k-i+1}Y'_{t+k-j+1}\bigr)\bigr|.
\]
Lemma \ref{lem:davydov} bounds each element of the sum by a multiple of $\alpha(|k|)^{1-2/r}$, which is summable by assumption \ref{assump:mixing}, so
\[
T =\; \sum_{k = -\infty}^\infty
\bigl|\operatorname{Cov}\bigl(X_{t-i+1}Y'_{t-j+1},\,X_{t+k-i+1}Y'_{t+k-j+1}\bigr)\bigr|
\;<\;\infty,
\]
and therefore
\begin{equation}
\label{eq:boundedvar}
\operatorname{Var}\bigl((\hat{\bm{\Sigma}}_{XY'})_{ij}\bigr)
\le\frac{T}{n-p}\to 0 \quad (n \to \infty).
\end{equation}
By the triangle inequality we have
\[\norm{\hat{\bm\Sigma}_{XY'}} \le \norm{\hat{\bm\Sigma}_{XY'}-\mathbb{E}\left\{\bm X_t(\bm Y'_t)^\T\right\}} + \norm{\mathbb{E}\left\{\bm X_t(\bm Y'_t)^\T\right\}}.\]
The first term on the right-hand side converges in probability to zero by \eqref{eq:boundedvar} and \eqref{eq:cheb}, and from Corollary \ref{cor:covs} it follows that $\mathbb{E}\{\bm{X}_t(\bm{Y}'_t)^{\T}\}\to 0$.
Hence, $\hat{\bm \Sigma}_{XY'}\overset{\pr}{\to} 0$. An identical argument gives $\hat{\bm{s}}_{XY'} \overset{\pr}{\to} 0$. This implies that $\hat{\bm R} - \hat{\bm{\Sigma}}_{XX}\overset{\pr}{\to} 0$ and  we have shown that $\hat{\bm{\Sigma}}_{XX} \overset{\pr}{\to} \bm{\Sigma}_{XX}$, which is positive definite by assumption \ref{assump:posdef}. Therefore, $\hat{\bm{R}}\overset{\pr}{\to} \bm{\Sigma}_{XX}$ and $\hat{\bm{R}}$ is invertible with probability approaching one. Substituting this into \eqref{eq:block2} and applying the continuous mapping theorem gives $\hat{\bm{\delta}} \overset{\pr}{\to}0,$ giving the final condition for the stated result. 
\end{proof}

\subsection{Proof of Lemma~\ref{lem:rates}}
\label{subsec:proofrates}
\begin{proof}
Every coordinate of $\hat{\bm\Gamma}_{XY'}$ is of the form
$(n-p)^{-1}\sum_{t\in\mathcal T}v_t$ with $v_t$ a product of two entries of
$\bm V_t$, and there are finitely many such coordinates, so
it suffices to bound one. Let $m\ge 0$ and take $v_t=X_tY_{t-m}$, the remaining
coordinates are handled in the same way. By stationarity,
\[
\operatorname{Var}\Bigl\{(n-p)^{-1}\sum_{t}v_t\Bigr\}
\le
\frac{1}{n-p}\sum_{k\in\mathbb Z}
\bigl|\operatorname{Cov}(v_t,v_{t+k})\bigr| .
\]
Write $\gamma_{XY}(m)=\mathbb{E}(X_tY_{t-m})$, so $\mathbb{E}(v_t)=\gamma_{XY}(m)$,
and take $k\ge 0$ by symmetry. If $k>m$, Lemma~\ref{lem:davydov} applies to
$v_t$ and $v_{t+k}$ directly, their windows being separated by $k-m$. If $k<m$,
regroup by series,
\[
\operatorname{Cov}(v_t,v_{t+k})
=\operatorname{Cov}\bigl(Y_{t-m}Y_{t+k-m},\,X_tX_{t+k}\bigr)
+\gamma_X(k)\gamma_Y(k)-\gamma_{XY}(m)^2 ,
\]
and apply Lemma~\ref{lem:davydov}, for some $C<\infty$ independent of
$k$ and $m$,
\[
\bigl|\operatorname{Cov}(v_t,v_{t+k})\bigr|
\le C\,\alpha\bigl(|k-m|\bigr)^{1-2/r}
+\bigl|\gamma_X(k)\gamma_Y(k)\bigr|
+\gamma_{XY}(m)^2 \quad (k\neq m).
\]
Summing over $|k|<n$: each value of $|k-m|\ge 1$ is attained at most twice, so
the first term contributes at most $2C\sum_{j\ge1}\alpha(j)^{1-2/r}<\infty$; the
second is summable since $|\gamma_X(k)\gamma_Y(k)|\le C\alpha(k)^{1-2/r}$,
again by Lemma~\ref{lem:davydov} and the third term contributes at most
$2n\,\gamma_{XY}(m)^2=o(1)$. Chebyshev's inequality applied to
each of the coordinates gives
\[
\bigl\|\hat{\bm\Gamma}_{XY'}-\bm\Gamma_{XY'}\bigr\|=O_p(n^{-1/2}).
\]

For the cross-moments, the triangle inequality gives us
\[
\bigl\|\hat{\bm\Sigma}_{XY'}\bigr\|
\le \bigl\|\hat{\bm\Sigma}_{XY'}-\bm\Sigma_{XY'}\bigr\|
 + \bigl\|\bm\Sigma_{XY'}\bigr\|
= O_p(n^{-1/2}) + o(n^{-1/2}),
\]
since the corresponding block of $\bm\Gamma_{XY'}$ is zero, and identically for $\hat{\bm s}_{XY'}$.

For the within-series moments, Lemma~\ref{lem:crossmoments} gives convergence
in probability to $\allowbreak \bm\Sigma_{YY},\bm\Sigma_{XX},\allowbreak\bm s_{Y},\sigma^{2}_{Y}$,
so each is $O_p(1)$.
\end{proof}

\subsection{Proof of Lemma~\ref{lem:bootfstath0}}
\label{subsec:proofbootfstath0}
 \begin{proof}
     Firstly, we claim that $F_{X \to Y'} \overset{d}{\to}\chi^2_p/p$. This is non-trivial, since the shifting can cause changes in dependencies for future error terms. As we shift $Y$ into the past, we must consider $\operatorname{Cov}(\epsilon^Y_{t+1-S},Y'_i:i\leq t)$ and $\operatorname{Cov}(\epsilon^Y_{t+1-S},X_i:i\leq t)$, since Lemma \ref{lem:pivotal} requires these to be zero implicitly (zero correlation is equivalent to independence since they are Gaussian). The first case will always hold for any $S$, which can be verified trivially. However, if we have some cross-dependence it is not necessarily true that the second case holds for finite $S$, but we can show that as $S$ grows, this covariance decays to zero. 

     Since we have a stationary \VAR\ process, we can represent our system in an infinite order vector moving average representation \citep[Section 2.1.2]{Lutkepohl2005}, that is for $\{Z\} = \{X,Y\}$
     \[Z_t = \sum_{j=0}^\infty\bm\Psi_j\bm\epsilon_{t-j},\quad\bm{\epsilon}_t = \begin{pmatrix}\epsilon_t^X \\ \epsilon_t^Y\end{pmatrix},\]
    and $\bm{\Psi}_j$ is a $2 \times 2$ geometrically decaying matrix of coefficients, such that there exists a real $C < \infty$ and $\rho \in (0,1)$ whereby $\norm{\bm{\Psi}_j} \leq C\rho^j$, see \citet[Section 3.4]{Hamilton1994} for a similar example, or it can be derived from \citet[Corollary 5.6.14]{Horn2012} by re-arrangement.

    Since we have a finite matrix, it follows that each entry is also bounded by the same proportional law, that is for some real $K < \infty$
    \[|(\bm \Psi_j)_{ab}| \;\leq K\norm{\bm{\Psi}_j}, \quad (a,b=1,2),\]
implying that there exists for some real $C' < \infty$
\begin{equation}
    \label{eq:psibd}
|(\bm \Psi_j)_{11}|,|(\bm \Psi_j)_{12}|,|(\bm \Psi_j)_{21}|,|(\bm \Psi_j)_{22}| \leq C'\rho^j.
\end{equation}

We can express the covariance between $X$ and the shifted $Y$ errors as a function of this bound
\[X_t = \sum_{j=0}^\infty \Big( (\bm\Psi_j)_{11}\,\epsilon^X_{t-j} + (\bm\Psi_j)_{12}\,\epsilon^Y_{t-j} \Big),\]
\[\operatorname{Cov}(\epsilon^Y_{t+1-S}, X_t) = (\bm\Psi_{S-1})_{12}\,\operatorname{Cov}(\epsilon^Y_{t+1-S},\epsilon^Y_{t+1-S}) + (\bm\Psi_{S-1})_{11}\,\operatorname{Cov}(\epsilon^Y_{t+1-S},\epsilon^X_{t+1-S})\]
\[= (\bm\Psi_{S-1})_{12}\,\sigma_Y^2 + (\bm\Psi_{S-1})_{11}\,\sigma_{XY}.\]
By the triangle inequality and substituting in \eqref{eq:psibd}
\[\big|\operatorname{Cov}(\epsilon^Y_{t+1-S},X_t)\big| \le \big|(\bm\Psi_{S-1})_{12}\big|\,\sigma_Y^2 + \big|(\bm\Psi_{S-1})_{11}\big|\,|\sigma_{XY}| \le C'\rho^{S-1}\big(\sigma_Y^2+|\sigma_{XY}|\big).\]

It follows from the fact that $\sigma_Y$ and $\sigma_{XY}$ are finite that
\[\big|\operatorname{Cov}(\epsilon^Y_{t+1-S},X_t)\big| = O(\rho^S),\]
meaning that since $|\rho|<1$, $\epsilon^{Y}_{t+1-S}=\epsilon^{Y'}_{t+1}\perp (X_i,Y'_i: i\leq t)$ for large $S$. We can therefore apply Lemma \ref{lem:pivotal} to $F_{X\to Y'}$, giving us
\begin{equation}
\label{eq:hshiftlim}
nh(\hat{\bm{\Gamma}}_{XY'}) \overset{d}{\to}\chi^2_p.
\end{equation}

From the proof of Theorem \ref{theorem:consistency}, we have
\[n^{1/2}\Delta_{XY'} \overset{d}{\to} \mathcal{N}(0,\Lambda_{XY'}),\]
and \eqref{eq:bootclt2} gives us
 \begin{equation}
 \label{eq:deltaclt}
 n^{1/2}\Delta_{XY'}^*\overset{d}{\to} \mathcal{N}(0,\Lambda_{XY'}).
 \end{equation}
 To simplify notation, let $W'$, $W^*$ be random variables such that
 \[n^{1/2}\Delta_{XY'}\overset{d}{\to}W',\quad n^{1/2}\Delta_{XY'}^*\overset{d}{\to}W^*.\]

From \eqref{eq:hrate} and \eqref{eq:hshiftlim}, we have that
\begin{equation}
\label{eq:nhchi}
nh(\hat{\bm{\Gamma}}_{XY'}) \overset{d}{\to} \dfrac 12W'^\T HW' \overset{d}{=} \chi^2_p.
\end{equation}

The continuous mapping theorem and the fact that $\hat{\bm{\Gamma}}_{XY'}\overset{\pr}{\to} \bm{\Gamma}_{XY'}$ gives us that $H' = \nabla^2h(\hat{\bm{\Gamma}}_{XY'})\overset{\pr}{\to} H = \nabla^2h(\bm{\Gamma}_{XY'})$. Also, $W^* \overset{d}{=}W'$.

 From re-arranging \eqref{eq:taylorboot}, noting $H' \overset{\pr}{\to} H$ and applying the continuous mapping theorem, we have
 \begin{equation}
     \label{eq:hstarlim}
nh(\hat{\bm{\Gamma}}^*_{XY'}) \overset{d}{\to} \dfrac{1}{2}(W^* + W')^\T H(W^*+W').
 \end{equation}

We now draw on existing literature to prove the independence of $W^*$ and $W'$. Let $\mathcal{L}(\xi)$ represent the probability distribution/law of a random variable $\xi$ on $\pr$ and let $\mathcal{L}^*(\xi)$ be the equivalent on $\pr^*$. Let $d_{\mathrm{BL}}$ represent the bounded Lipschitz metric, that is
\[d_{\mathrm{BL}}(P,Q) = \sup_{f} \left| \int f\,dP - \int f\,dQ \right|,\]
for bounded Lipschitz functions $f$. By the triangle inequality, 
\[
d_{\mathrm{BL}}\bigl\{\mathcal{L}^*(n^{1/2}\Delta_{XY'}^*),\ \mathcal{L}(n^{1/2}\Delta_{XY'})\bigr\} \leq\]
\[d_{\mathrm{BL}}\bigl\{\mathcal{L}^*(n^{1/2}\Delta_{XY'}^*),\ \mathcal{N}(0,\Lambda_{XY'})\bigr\} + d_{\mathrm{BL}}\bigl\{\mathcal{N}(0,\Lambda_{XY'}),\ \mathcal{L}(n^{1/2}\Delta_{XY'})\bigr\} \overset{\pr}{\to} 0,
\]
convergence following from \eqref{eq:sampleclt} and \eqref{eq:deltaclt}.

We can therefore invoke \citet[Lemma 2.2 equivalencies $a$ and $c$]{BucherKojadinovic2019} for bootstrap and sample fluctuations, giving us
\[\mathcal{L}(n^{1/2}\Delta_{XY'}^*,\,n^{1/2}\Delta_{XY'}) \overset{d}{\to} \mathcal{N}(0,\Lambda_{XY'}) \otimes \mathcal{N}(0,\Lambda_{XY'}).\]
The above states that $(W',W^*)$ has joint distribution equal to the product of their marginals, implying $W'$ and $W^*$ are independent. It follows from independence that $W' + W^* \sim \mathcal{N}(0,2\Lambda_{XY'})$.

Let us define $W$ such that $(W^* + W') = 2^{1/2}W$. We therefore have $W' \overset{d}{=}W$. By the fact that $H' \overset{\pr}{\to} H$, we can apply Slutsky's theorem and a substitution from our previous remark such that
\begin{equation}
\label{eq:twochi}
    \dfrac{1}{2}\left(W^* + W'\right)^\T H\left(W^*+W'\right) \overset{d}{=} \dfrac12 (2^{1/2}W)^\T H(2^{1/2}W) = 2\left(\dfrac{1}{2}W^\T HW\right)\overset{d}{=}2\chi^2_p.
    \end{equation}
The last equality follows from $W \overset{d}{=} W'$ and \eqref{eq:nhchi}. Equation \eqref{eq:fstarlim} follows from substituting \eqref{eq:twochi} into \eqref{eq:hstarlim}.
\end{proof}

\subsection{Proof of Proposition~\ref{prop:equiv}}
\label{subsec:proofequiv}
\begin{proof}
Under a block bootstrap draw we can define
\[\tilde{Y}'^*_{t+1} = {Y}'^*_{t+1} - (\bm{X}^*_t)^\T \hat{\bm \delta}.\]
Since $\hat{\bm{\Sigma}}_{XX}^*,\hat{\bm{\Sigma}}_{XY'}^*,\hat{\bm{\Sigma}}_{Y'Y'}^*$ only depend on $X^*_t,Y'^*_t$ which are unchanged from the centring, this will be identical between $\hat{\bm{\Gamma}}^*_{X\tilde{Y}'}$ and $\hat{\bm{\Gamma}}^*_{XY'}$. The co-ordinates corresponding to $\hat{\bm{s}}_{XY'}^*$, $\hat{\bm{s}}_{Y'}^*$ and $\hat{\sigma}^{2*}_{Y'}$ will change however, from \eqref{eq:sxadj} and \eqref{eq:syadj} we have
\[\hat{\bm{s}}_{X\tilde{Y}'}^* = \hat{\bm{s}}_{XY'}^* - \hat{\bm{\Sigma}}_{XX}^* \hat{\bm{\delta}}, \quad  \hat{\bm{s}}_{\tilde{Y}'}^* = \hat{\bm{s}}_{Y'}^* - \hat{\bm{\Sigma}}_{XY'}^{*\T} \hat{\bm{\delta}}.\]
Let
\[\Delta^*_{XY'} = \hat{\bm{\Gamma}}_{XY'}^*-\hat{\bm{\Gamma}}_{XY'}, \quad \Delta^*_{X\tilde{Y}'} = \hat{\bm{\Gamma}}_{X\tilde{Y}'}^*-\hat{\bm{\Gamma}}_{X\tilde{Y}'},\]
\[\Delta^*_{X\tilde{Y}'}  - \Delta^*_{XY'} =   -\begin{pmatrix} 0 \\ 0 \\ 0 \\ \bigl(\hat{\bm{\Sigma}}_{XY'}^{*\T} - \hat{\bm{\Sigma}}_{XY'}^{\T}\bigr)\hat{\bm{\delta}} \\ \bigl(\hat{\bm{\Sigma}}_{XX}^{*} - \hat{\bm{\Sigma}}_{XX}\bigr)\hat{\bm{\delta}} \\
O_p(1/n)\end{pmatrix}.
\]

The order of the final entry follows trivially from expanding $(\tilde{Y}'_{t+1})^2$.

\eqref{eq:bootclt2} ensures that $(\hat{\bm{\Sigma}}_{XX}^{*} - \hat{\bm{\Sigma}}_{XX})$ and $(\hat{\bm{\Sigma}}_{XY'}^{*\T} - \hat{\bm{\Sigma}}_{XY'}^{\T})$ are $O_p(n^{-1/2})$.

We have that $n^{1/2}(\hat{\bm{\delta}}-\bm{\delta})$ is a bounded random variable (by OLS consistency, or equivalently by \citet[Theorem 1.7]{Ibragimov1962}) and $\bm{\delta} = O_p(n^{-1/2})$, therefore $\hat{\bm{\delta}} = O_p(n^{-1/2})$. It follows from Slutsky's that
\begin{equation}
\label{eq:deltadiff}
\Delta^*_{X\tilde{Y}'}  - \Delta^*_{XY'} = O_p(1/n).
\end{equation}
Similarly
\[\hat{\bm{\Gamma}}_{X\tilde{Y}'} - \hat{\bm{\Gamma}}_{XY'} = -\begin{pmatrix}0\\0\\0\\ \hat{\bm{\Sigma}}_{XY'}^\T\hat{\bm{\delta}}\\ \hat{\bm{\Sigma}}_{XX}\hat{\bm{\delta}} \\ O_p(1/n)\end{pmatrix},\]
as $\hat{\bm{\Sigma}}_{XX},\hat{\bm{\Sigma}}_{XY'}=O_p(1)$ and $\hat{\bm{\delta}}=O_p(n^{-1/2})\overset{\pr}{\to} 0$, the right-hand side is $O_p(n^{-1/2})\overset{\pr}{\to} 0$, so since $\hat{\bm{\Gamma}}_{XY'}\overset{\pr}{\to}\bm{\Gamma}_{XY'}$ (Lemma~\ref{lem:crossmoments}), Slutsky's gives
\begin{equation}
\label{eq:gamconvergence}
\hat{\bm{\Gamma}}_{X\tilde{Y}'}\overset{\pr}{\to}{\bm{\Gamma}}_{XY'}.
\end{equation}

As before,
\begin{equation}
\label{eq:delrate}
\Delta^*_{XY'} = O_p(n^{-1/2}).
\end{equation}
Note that
\begin{equation}
\label{eq:hbootexp}
h(\hat{\bm{\Gamma}}_{XY'}^*) = h(\hat{\bm{\Gamma}}_{XY'}) + \nabla h(\hat{\bm{\Gamma}}_{XY'})^\T\Delta_{XY'}^*+\dfrac{1}{2}\Delta_{XY'}^{*\T}H'\Delta_{XY'}^*+o_p\left(\norm{\Delta_{XY'}^*}^2\right),
\end{equation}
where $H' = \nabla^2 h(\hat{\bm{\Gamma}}_{XY'})$.
A bootstrap realization of the statistic-level adjustment following from \eqref{eq:adjstat} and \eqref{eq:hbootexp} is
\[
    \tilde{F}^*_{X \to Y'} = \dfrac{n-3p-1}{p}\left(\dfrac{1}{2}\Delta_{XY'}^{*\T}H'\Delta_{XY'}^*+o_p(1/n)\right).
\]
Consider from \eqref{eq:adjdata} the data-level substitution
\[\dfrac{n-3p-1}{p}h(\hat{\bm{\Gamma}}_{X\tilde{Y}'}^*),\]
and consider the Taylor expansion of $h(\hat{\bm{\Gamma}}_{X\tilde{Y}'}^*)$
\[h(\hat{\bm{\Gamma}}_{X\tilde{Y}'}^*) = \underbrace{h(\hat{\bm{\Gamma}}_{X\tilde{Y}'})}_{0} + \underbrace{\nabla h(\hat{\bm{\Gamma}}_{X\tilde{Y}'})^\T\Delta_{X\tilde{Y}'}^*}_{0}+\dfrac{1}{2}\Delta_{X\tilde{Y}'}^{*\T}\tilde{H}'\Delta_{X\tilde{Y}'}^* + o_p(1/n),\]
where $\tilde{H}' = \nabla^2 h(\hat{\bm{\Gamma}}_{X\tilde{Y}'})$.

From \eqref{eq:gamconvergence} and Lemma~\ref{lem:crossmoments}, we have that $\hat{\bm{\Gamma}}_{X\tilde{Y}'},\hat{\bm{\Gamma}}_{XY'} \overset{\pr}{\to} \bm{\Gamma}_{XY'}$, and by the continuity of $\nabla^2h$ and the CMT
\[H',\tilde{H}' \overset{\pr}{\to} H,\]
where $H = \nabla^2 h(\bm{\Gamma}_{XY'})$.

The difference between the data-level and statistic-level corrections is therefore
\[\Delta_{X\tilde{Y}'}^{*\T}\tilde{H}'\Delta_{X\tilde{Y}'}^{*} - \Delta_{XY'}^{*\T}H'\Delta_{XY'}^{*} =\]
\[\Delta_{XY'}^{*\T}(\tilde{H}'-H')\Delta_{XY'}^{*}+2\Delta_{XY'}^{*\T}\tilde{H}'(\Delta_{X\tilde{Y}'}^{*}-\Delta_{XY'}^{*})+(\Delta_{X\tilde{Y}'}^{*}-\Delta_{XY'}^{*})^\T\tilde{H}'(\Delta_{X\tilde{Y}'}^{*}-\Delta_{XY'}^{*}).\]
From \eqref{eq:deltadiff}, \eqref{eq:delrate} and the fact that $\tilde{H}', H' = O_p(1)$ (since they both tend in probability to $H$ which is a continuous function of $\bm{\Gamma}_{XY'}$, a fixed point)
\[\Delta_{XY'}^{*\T}(\tilde{H}'-H')\Delta_{XY'}^{*} = O_p(n^{-1/2})\,o_p(1)\,O_p(n^{-1/2})=o_p(1/n),\]
\[ 2\Delta_{XY'}^{*\T}\tilde{H}'(\Delta_{X\tilde{Y}'}^{*}-\Delta_{XY'}^{*})=O_p(n^{-1/2})\,O_p(1)\,O_p(1/n) = O_p(n^{-3/2})=o_p(1/n),\]
\[(\Delta_{X\tilde{Y}'}^{*}-\Delta_{XY'}^{*})^\T\tilde{H}'(\Delta_{X\tilde{Y}'}^{*}-\Delta_{XY'}^{*}) = O_p(1/n)\,O_p(1)\,O_p(1/n) = O_p(1/n^2)=o_p(1/n).\]
It follows that the difference between the two quadratic forms is $o_p(1/n)$.
This leaves us with the difference between the two $F$-statistics as
\[\dfrac{n-3p-1}{p}h(\hat{\bm{\Gamma}}_{X\tilde{Y}'}^*)-\tilde{F}^*_{X\to Y'} =O(n)o_p(1/n)+O_p(n)\{o_p(1/n)+o_p(1/n)\}\]
\[=O_p(n)o_p(1/n) + O_p(n)o_p(1/n) = o_p(1).\]
The proposition's stated result \eqref{eq:equivalence} follows.
\end{proof}

\subsection{Proof of Lemma~\ref{lem:ftilde}}
\label{subsec:proofftilde}
\begin{proof}
    We have the following form for a bootstrap realization of the adjusted statistic
    \[\tilde{F}^*_{X \to Y'} = \dfrac{n-3p-1}{p}\left(\dfrac{1}{2}\Delta_{XY'}^{*\T}H'\Delta_{XY'}^*+o_p(1/n)\right), \quad H' = \nabla^2h(\hat{\bm{\Gamma}}_{XY'}).\]
The derivation for this is shown in the proof of Proposition \ref{prop:equiv}, it can also be reconstructed from \eqref{eq:adjstat}. Recall from \eqref{eq:bootclt2}, that we have
    \[n^{1/2}\Delta_{XY'}^* \overset{d}{\to}W^*,\quad W^* \sim \mathcal{N}(0,\Lambda_{XY'}).\]
    Additionally recall from the proof of Lemma \ref{lem:bootfstath0} that $H' \overset{\pr}{\to} H$. By Slutsky's theorem and the continuous mapping theorem we have
    \[\dfrac{n}{2} \Delta^{*\T}_{XY'}H'\Delta^*_{XY'}= \dfrac12(n^{1/2}\Delta^*_{XY'})^\T H' (n^{1/2}\Delta^*_{XY'})\overset{d}{\to}\dfrac{1}{2}W^{*\T}HW^*.\]
Since $W^* \overset{d}{=} W'$ and $W'^\T HW'/2\overset{d}{=}\chi^2_p$ as shown in the proof of Lemma \ref{lem:bootfstath0}, we have
    \[n\left( \dfrac12 \Delta^{*\T}_{XY'}H'\Delta^*_{XY'}+o_p(1/n)\right)\overset{d}{\to} \chi^2_p.\]
It follows from $(n-3p-1)/(np) \to 1/p$ that
    \[\tilde{F}^*_{X\to Y'} \overset{d}{\to} \chi^2_p/p,\]
    as required.
\end{proof}

\subsection{Proof of Theorem~\ref{theorem:h0num2}}
\label{subsec:proofh0num2}
\begin{proof}
    By Lemma~\ref{lem:pivotal}, $F_{X \to Y} \overset{d}{\to}\chi^2_p/p$ where $\chi^2_p/p$ is continuous so admits a well defined $(1-\alpha)$-quantile $q_{1-\alpha} \in (0,\infty)$ for any $\alpha \in (0,1)$.

    By Lemma~\ref{lem:ftilde}, $\tilde{F}^*_{X\to Y'} \overset{d}{\to}\chi^2_p/p$, i.e., the same law as $F_{X \to Y}$.

    By \citet[Theorem 3.1]{SunLahiri2006} we have $\tilde{q}^*_{1-\alpha}-\hat{q}_{1-\alpha} \overset{\pr}{\to} 0$ where $\hat{q}_{1-\alpha}$ is the sample equivalent. Since $\tilde{F}^*_{X\to Y'}$ converges to a continuous distribution, the corresponding quantiles converge: $\hat{q}_{1-\alpha} \to q_{1-\alpha}$. The CMT therefore gives
    \[\pr(F_{X\to Y}>\tilde{q}_{1-\alpha}^* \, |\, H_0) \to \pr(\chi^2_p/p > q_{1-\alpha})=  \alpha,\]
    as required.
\end{proof}

\section{Bias corrections}
\label{subsec:extrabiascorr}
\begin{figure}[!htbp]
    \centering
    \includegraphics[width=1\linewidth]{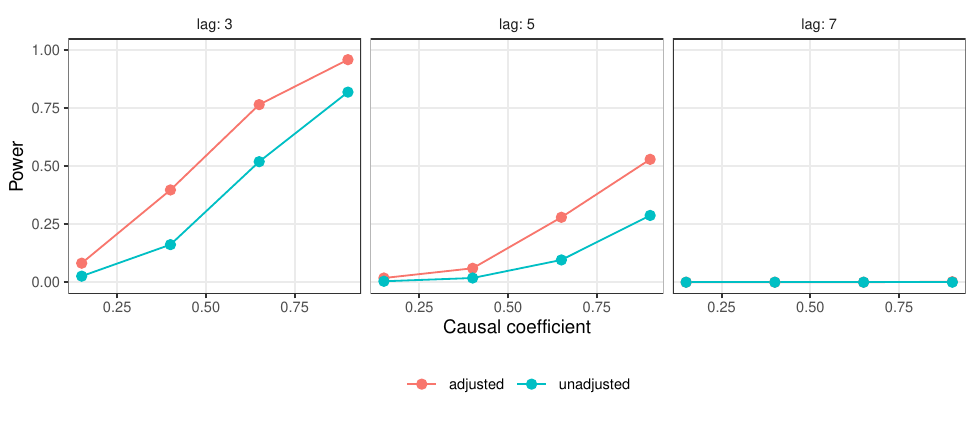}
    \caption{Power of the shifted block bootstrap test using $F^*_{X \to Y'}$ (unadjusted) and $\tilde{F}^*_{X\to Y'}$ (adjusted) with $n = 40,
    \,S = 20$.}
    \label{fig:powerplot40}
\end{figure}

The following plots show the adjusted against the unadjusted $F$-statistic for different values of $n$ and $S$. As discussed in the main body, we only see a contradiction to the conclusions of Section \ref{subsec:biascorr} for the $p > \ell$ case (right panel of Fig.~\ref{fig:powerplot40} where $\ell = \lfloor n^{14/29}\rfloor=5$), in which case the MBB is ineffective due to insufficient block length size.

\begin{figure}[!htbp]
    \centering
\includegraphics[width=1\linewidth]{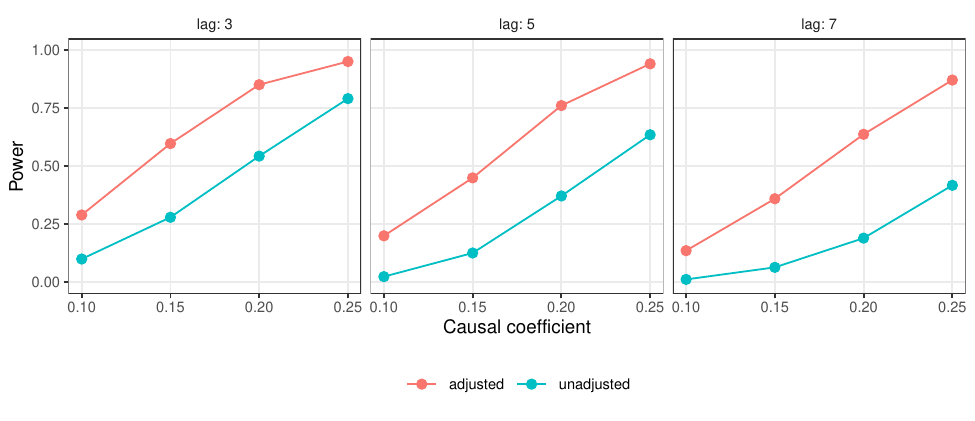}
    \caption{Power of the shifted block bootstrap test using $F^*_{X \to Y'}$ (unadjusted) and $\tilde{F}^*_{X\to Y'}$ (adjusted) with $n = 250$,\, $S = 50$.}
    \label{fig:powerplot250}
\end{figure}

\section{Sensitivity analysis}
\label{subsec:extrasensitivityanalysis}

We conduct a grid search over the shift size $S$ and block length $\ell$ to demonstrate both the robustness of the procedure to slight misspecification of this procedure, and to further justify our choices of $S$ and $\ell$. Recall from Section \ref{subsec:biascorr} we cite $S=100$ and $\ell = \lfloor n^{14/29}\rfloor = 28$ for $n =1000$ as our chosen hyperparameters. 

\begin{table}[!htbp]
\tbl{Empirical size of the adjusted $F$-statistic across lag order $p$, block length $\ell$, and shift $S$ ($n=1000$ time series length, $B=200$ bootstrap resamples, $N=500$ Monte Carlo replications, $\alpha=0.05$). Data generated from \eqref{eq:var} with $\phi_{11,i}=\phi_{22,i}=0.5/p$ for $i \in \{1,\dots,p\}$, with all other coefficients zero.}
{\begin{tabular}{cccccc}
 & & \multicolumn{4}{c}{$S$} \\
$p$ & $\ell$ & $8$ & $25$ & $100$ & $250$ \\
\midrule
\multicolumn{6}{l}{\textit{$p=1$}} \\
 & 8  & 0.058 & 0.052 & 0.046 & 0.044 \\
 & 20 & 0.048 & 0.066 & 0.078 & 0.042 \\
 & 28 & 0.060 & 0.046 & 0.054 & 0.052 \\
 & 50 & 0.046 & 0.052 & 0.050 & 0.058 \\[4pt]
 \midrule
\multicolumn{6}{l}{\textit{$p=3$}} \\
 & 8  & 0.038 & 0.048 & 0.052 & 0.050 \\
 & 20 & 0.076 & 0.060 & 0.050 & 0.046 \\
 & 28 & 0.042 & 0.058 & 0.058 & 0.056 \\
 & 50 & 0.046 & 0.068 & 0.078 & 0.040 \\[4pt]
 \midrule
\multicolumn{6}{l}{\textit{$p=5$}} \\
 & 8  & 0.058 & 0.048 & 0.050 & 0.050 \\
 & 20 & 0.066 & 0.040 & 0.058 & 0.042 \\
 & 28 & 0.046 & 0.070 & 0.042 & 0.062 \\
 & 50 & 0.058 & 0.040 & 0.038 & 0.040 \\[4pt]
 \midrule
\multicolumn{6}{l}{\textit{$p=7$}} \\
 & 8  & 0.042 & 0.054 & 0.054 & 0.046 \\
 & 20 & 0.036 & 0.038 & 0.058 & 0.046 \\
 & 28 & 0.042 & 0.038 & 0.038 & 0.044 \\
 & 50 & 0.044 & 0.038 & 0.046 & 0.062 \\
\end{tabular}}
\label{tab:sens}
\end{table}

While for all $S$ values tested in Table~\ref{tab:sens} the size is well adjusted, the variance of these values around $\alpha$ decreases as we increase $S$. We observe for $S = (8,25,100,250)$: standard deviations of $(0.011,0.011,0.012,0.007)$ respectively. 

\section{Comparison study}

\subsection{Models used}
\label{subsec:models}
\noindent\textit{Model 1.} White noise
\begin{align*}
X_t &= \epsilon_t^X, \\
Y_t &= \epsilon_t^Y.
\end{align*}
\textit{Model 2.} White noise with linear interaction
\begin{align*}
X_t &= \epsilon_t^X, \\
Y_t &= \epsilon_t^Y + 0.1\epsilon^X_{t-3}.
\end{align*}
\textit{Model 3.} VAR with linear interaction
\begin{align*}
X_t &= 0.5X_{t-1} + \epsilon_t^X, \\
Y_t &= 0.5Y_{t-1} +\epsilon_t^Y + 0.1X_{t-3}.
\end{align*}
\textit{Model 4.} MA with non-linear interaction
\begin{align*}
X_t &= \epsilon_t^X + 0.5 \epsilon_{t-1}^X, \\
Y_t &= \epsilon_t^Y + 0.5 \epsilon_{t-1}^Y + 0.1\, \operatorname{sgn}(X_{t-3}) |X_{t-3}|^{3/4}.
\end{align*}
\textit{Model 5.} GARCH with linear interaction
\begin{align*}
X_t &= \eta^X_{t} + 0.6 \eta^X_{t-1}, \\
Y_t &= \eta^Y_{t} + 0.4 \eta^Y_{t-1} + 0.5 X_{t-3}, \\
\eta^X_{t} &= \sigma^X_{t} \epsilon^X_{t}, \\
\eta^Y_{t} &= \sigma^Y_{t} \epsilon^Y_{t}, \\
(\sigma^X_{t})^2 &= 0.1 + 0.2 (\eta^X_{t-1})^2 + 0.7 (\sigma^X_{t-1})^2, \\
(\sigma^Y_{t})^2 &= 0.1 + 0.2 (\eta^Y_{t-1})^2 + 0.7 (\sigma^Y_{t-1})^2.
\end{align*}
\textit{Model 6.} Oscillatory process with linear interaction
\begin{align*}
X_t &= S_t^X + 1.5 \operatorname{sd}(S^X) \zeta_t^X,\\
Y_t &= S_t^Y + 1.5 \operatorname{sd}(S^Y)\zeta^Y_t + 0.8 X_{t-6},\\
S_{t}^X &= 1.94 \cos (2\pi /4)S_{t-1}^X - 0.97^2S_{t-2}^X + \epsilon_t^X,\\
S_{t}^Y &= 1.94 \cos (2\pi /7)S_{t-1}^Y - 0.97^2S_{t-2}^Y + \epsilon_t^Y.
\end{align*}
In the Gaussian simulations, $\epsilon^X_t,\epsilon^Y_t,\zeta_t^X,\zeta_t^Y$ are standard normal random variables, in the heavy-tailed case they follow the law of a $t_\nu$-distributed variable, where $t_\nu$ is a $t$-distributed random variable with $\nu = 2$ for noise terms corresponding to $X$ and $\nu =10$ for noise terms corresponding to $Y$. For Models 5 and 6 we use $\nu = 2.1$ for $X$ and $\nu = 10$ for $Y$ and rescale both to have unit variance. In each case, they are iid and mutually independent. 

\subsection{Algorithms}
\label{subsec:comparisonalgorithms}
To complement the mathematical overview provided in our introduction of the simulation study, we provide an algorithmic interpretation of the workflow of the study as well as the tests used:

\begin{algo}
\label{algo:datatesting}
Synthetic data testing algorithm.\\
\textsc{Inputs:} \texttt{tstype}, \texttt{tsparams}, \texttt{testselection}, \texttt{testparams}, $N$, $n$, $\alpha$. \\
\textsc{Return:} Table of rejection rates for $X \to Y$ and $Y \to X$
\begin{enumerate}[label=\arabic*., start=1, leftmargin=2.5em, itemsep=0.6em]
    \item \textsc{For} $i =1$ to $N$:
    \begin{enumerate}[label=(\alph*), leftmargin=2.5em, itemsep=0.4em]
        \item Generate a bivariate time series $(X, Y)$ of length $n$ using the selected preset \texttt{tstype} with parameters \texttt{tsparams}.
        \item Estimate maximum lag $p$ by fitting autoregressive models and minimizing \AIC.
        \item Execute the Granger causality tests corresponding to the true test selection booleans on both directions ($X \to Y$ and $Y \to X$) according to \texttt{testparams} where required.
        \item Store the resulting $p$-values.
    \end{enumerate}
    \item Compute the empirical rejection rate for each test by calculating the proportion of $p$-values $< \alpha$ across all $N$ iterations.
    \item Return the table containing the rejection rates.
\end{enumerate}
\end{algo}

\begin{algo}
Toda--Yamamoto (TY) test.\\
\textsc{Inputs:} Time series $X$ and $Y$, lag $p$, maximum integration order $d$ \\
\textsc{Return:} $p$-value evaluating Granger causality $X \to Y$
\begin{enumerate}[label=\arabic*., start=1, leftmargin=2.5em, itemsep=0.6em]
    \item Construct lag matrices for $X$ and $Y$ up to lag $k = p + d$.
    \item Fit unrestricted linear model by regressing $Y$ on an intercept and $k$ lags of both $X$ and $Y$. Compute $\RSS_1$.
    \item Fit restricted linear model by regressing  $Y$ on an intercept, $k$ lags of $Y$, and lags $p+1$ to $k$ of $X$. Compute $\RSS_0$.
    \item Compute the $F$-statistic on $\RSS_1$ and $\RSS_0$.
    \item Calculate $p$-value using the $F$-distribution.
\end{enumerate}
\end{algo}

\begin{algo}
Autoregressive sieve bootstrap test.\\
\textsc{Inputs:} Time series $X$ and $Y$, lag $p$, bootstrap repetitions $B$ \\
\textsc{Return:} $p$-value evaluating Granger causality $X \to Y$
\begin{enumerate}[label=\arabic*., start=1, leftmargin=2.5em, itemsep=0.6em]
    \item Compute $F_{X\to Y}$ using lag $p$.
    \item Fit a univariate AR model to $Y$ using OLS, selecting the optimal (not necessarily equal to $p$) lag $p'$ by \AIC\ and centre the fitted residuals.
    \item For $i= 1$ to $B$:
    \begin{enumerate}[label=(\alph*), leftmargin=2.5em, itemsep=0.4em]
        \item Resample centred residuals with replacement.
        \item Reconstruct the bootstrap series $Y^*$ recursively using the fitted AR coefficients, the resampled residuals, and the first $p'$ observations of $Y$.
        \item Compute the bootstrap $F$-statistic $F_{X\to Y^*}$ using $p$.
    \end{enumerate}
    \item Calculate the empirical $p$-value as the proportion of instances where $F_{X \to Y^*}$ is greater than $F_{X\to Y}$.
\end{enumerate}
\end{algo}

\begin{algo}
Robust Wald test.\\
\textsc{Inputs:} Time series $X$ and $Y$, lag $p$ \\
\textsc{Return:} $p$-value evaluating Granger causality $X \to Y$
\begin{enumerate}[label=\arabic*., start=1, leftmargin=2.5em, itemsep=0.6em]
    \item Fit the unrestricted model by regressing $Y$ on $p$ lags of both $X$ and $Y$.
    \item Fit the restricted model by regressing $Y$ on $p$ lags of $Y$ only.
    \item Compute the Wald test statistic to compare the unrestricted and restricted models, using a covariance matrix estimator consistent with heteroscedasticity.
    \item Calculate the $p$-value from the $F$-distribution.
\end{enumerate}
\end{algo}

\begin{algo}
Asymptotic $F$-test.\\
\textsc{Inputs:} Time series $X$ and $Y$, lag $p$ \\
\textsc{Return:} $p$-value evaluating Granger causality $X \to Y$
\begin{enumerate}[label=\arabic*., start=1, leftmargin=2.5em, itemsep=0.6em]
    \item Fit the unrestricted linear model by regressing $Y$ on an intercept, $p$ lags of $Y$, and $p$ lags of $X$. Compute $\RSS_1$.
    \item Fit the restricted linear model by regressing $Y$ on an intercept and $p$ lags of $Y$ only. Compute $\RSS_0$.
    \item Compute $F_{X \to Y}$ using $\RSS_1$ and $\RSS_0$.
    \item Calculate the $p$-value using the $F$-distribution.
\end{enumerate}
\end{algo}

\subsection{Empirical distribution of $\tilde{F}^*_{X \to Y'}$ and $F_{X \to Y}$}
\label{subsec:empiricalfdistribution}

As a supplement to the simulation study of Section \ref{subsec:comparisonstudy}, we provide the empirical distributions of the $\tilde{F}^*_{X \to Y'}$ values for each Model using the shifted block bootstrap.

\begin{figure}[!htbp]
    \centering
    \includegraphics[width=1\linewidth]{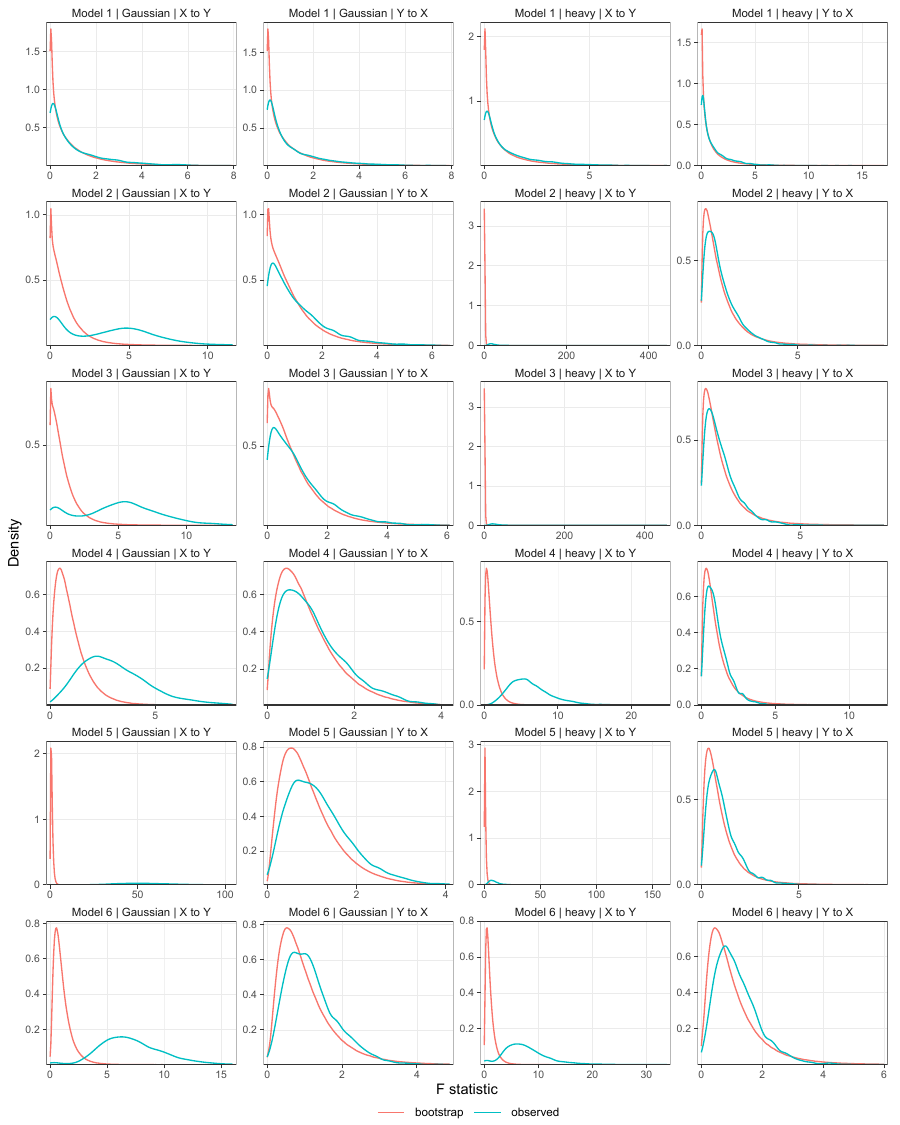}
    \caption{Empirical distribution of $\tilde{F}_{X \to Y'}^*$ and $F_{X \to Y}$ in the empirical comparison study for the shifted block bootstrap.}
    \label{fig:gridd}
\end{figure}

From Fig.~\ref{fig:gridd} we can observe that the distribution of $\tilde{F}^*_{X \to Y'}$ is impacted by the data generating process, giving us an alternative to the invariant parametric null distribution of the $F$-test. 

\section{Application to precipitation and river flow}

We provide some additional material relating to Section \ref{sec:empirical}. Firstly, consider an analogue of Algorithm~\ref{algo:datatesting} whereby we consider observed bivariate data, which we apply to the observations of river flow and precipitation.

\label{sec:extraempirical}
\begin{algo}
Observed data testing algorithm.\\
\textsc{Inputs:} \texttt{testselection},  $\alpha$, $N \times n$ time series matrices $\{\bm{X},\bm{Y}\}$. \\
\textsc{Return:} Table of rejection rates for $X \to Y$ and $Y \to X$
\begin{enumerate}[label=\arabic*., start=1, leftmargin=2.5em, itemsep=0.6em]
    \item \textsc{For} $i = 1$ to $N$:
    \begin{enumerate}[label=(\alph*), leftmargin=2.5em, itemsep=0.4em]
        \item Compute optimal lag $p$ based on minimum \AIC\ of fitted \VAR\ models. Let $X,Y$ be the $i$th rows of $\bm{X},\bm{Y}$. Compute $\ell$ and $S$ based on $n$.
        \item Execute the Granger causality tests corresponding to the true booleans in \texttt{testselection} on both directions ($X \to Y$ and $Y \to X$) according to $p$ and $S$ where required.
        \item Store the resulting $p$-values.
    \end{enumerate}
    \item Compute the empirical rejection rate for each test by calculating the proportion of $p$-values $< \alpha$ across all $N$ time series pairs.
    \item Return the table containing the rejection rates.
\end{enumerate}
\end{algo}

As mentioned in the main body, we use dynamic harmonic regression differencing \citep{Young1999} to deseasonalize our data before applying our testing procedure. As the series spans decades, a regular seasonal difference of 365 will drift out of sync over time due to leap years, and we find dynamic harmonic regression to be more effective in deseasonalizing our data.

We now present some further justification for the labelling of this data as non-Gaussian and heteroscedastic, as well as demonstrating the seasonality present in the data.

\begin{figure}[!htbp]
    \centering
    \includegraphics[width=0.75\linewidth]{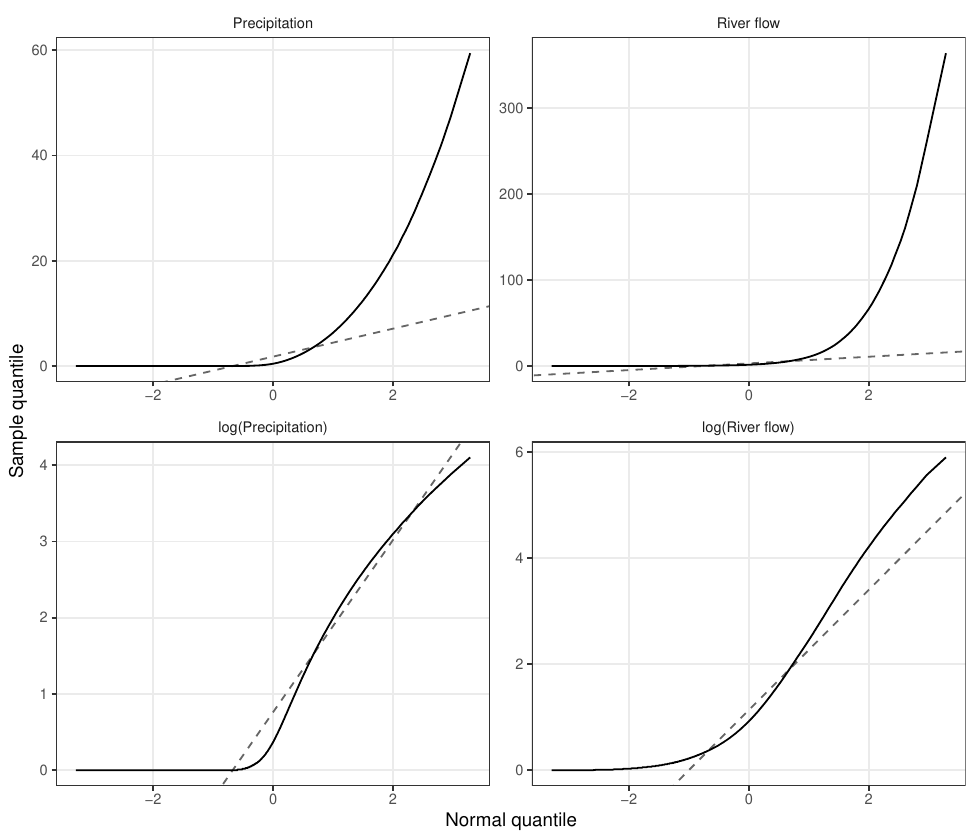}
    \caption{QQ plots comparing empirical quantiles with standard normal quantiles. Top left: precipitation, top right: river flow, bottom left: $\log$(precipitation), bottom right: $\log$(river flow).}
    \label{fig:qq}
\end{figure}

Figure~\ref{fig:qq} shows rather unambiguously that the data is not consistent with that generated from a Gaussian data generating process and Table~\ref{tab:kurtosis} provides us with skewness and excess kurtosis statistics, which further paint an image of skewed non-Gaussian data. Taking station 39017 as a sample, we have heavily right-skewed data as well as evidence to suggest the data is leptokurtic, or heavy tailed \citep[Chapter 2, Page 94]{Hair2010}.

\begin{figure}[!htbp]
    \centering
    \begin{minipage}[b]{0.46\linewidth}
        \centering
        \includegraphics[width=\linewidth]{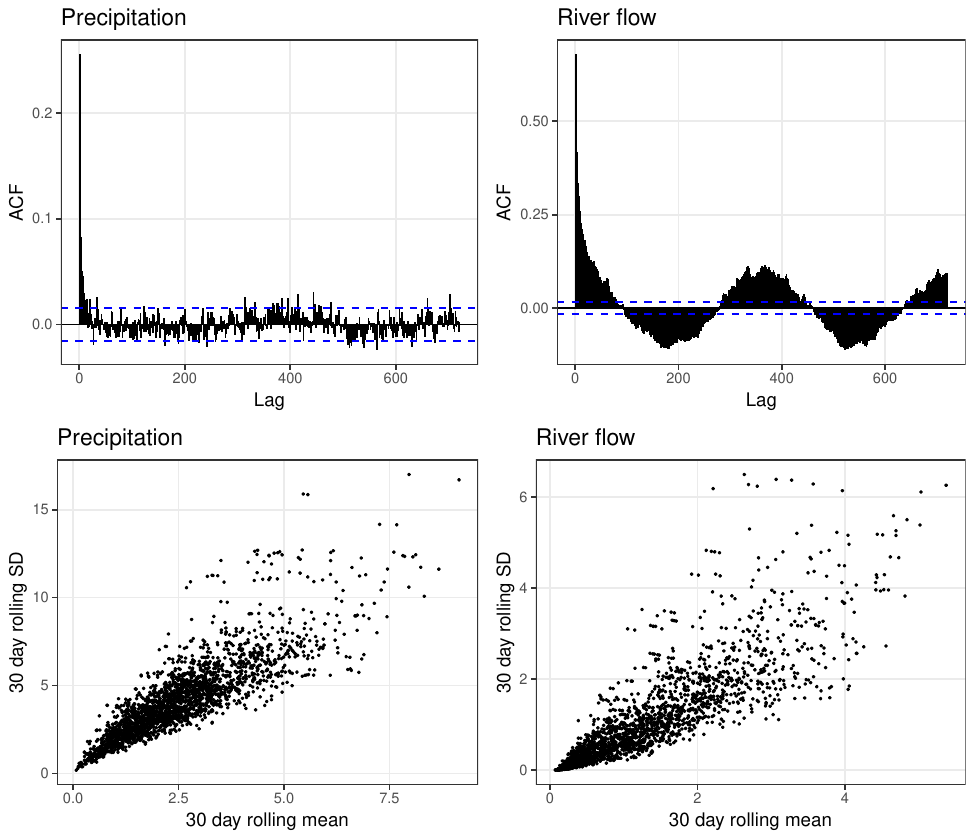}\\[2pt]
        {\small Station 24004}
    \end{minipage}\hfill
    \begin{minipage}[b]{0.46\linewidth}
        \centering
        \includegraphics[width=\linewidth]{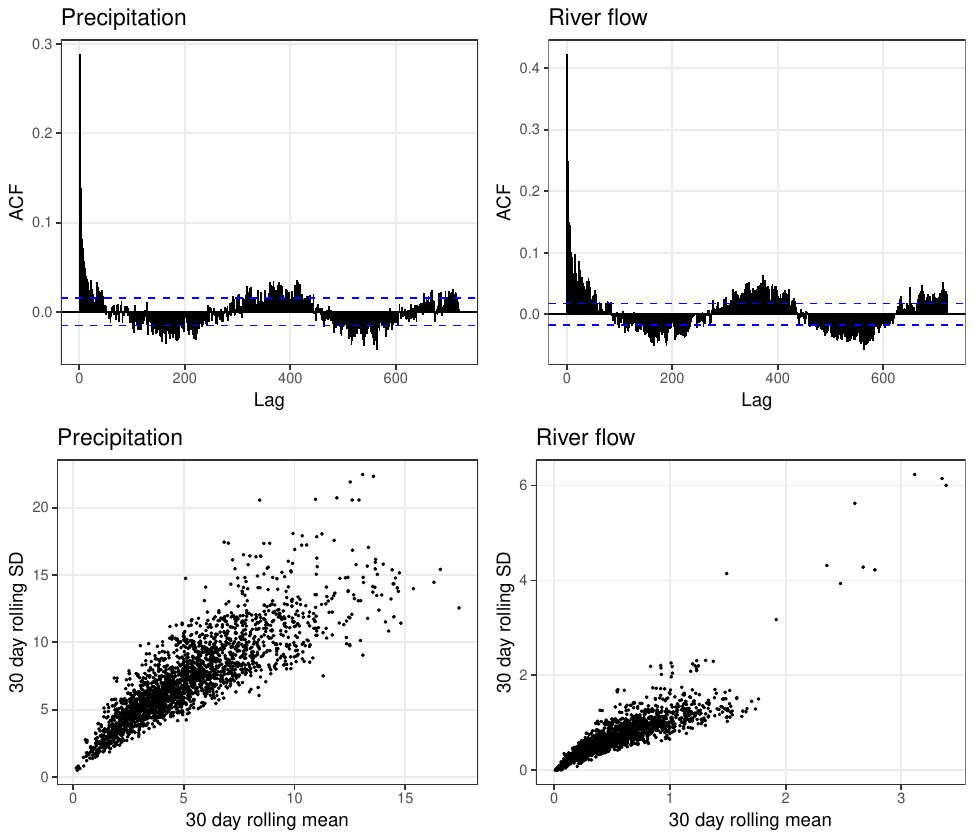}\\[2pt]
        {\small Station 25003}
    \end{minipage}

    \vspace{0.5em}

    \begin{minipage}[b]{0.46\linewidth}
        \centering
        \includegraphics[width=\linewidth]{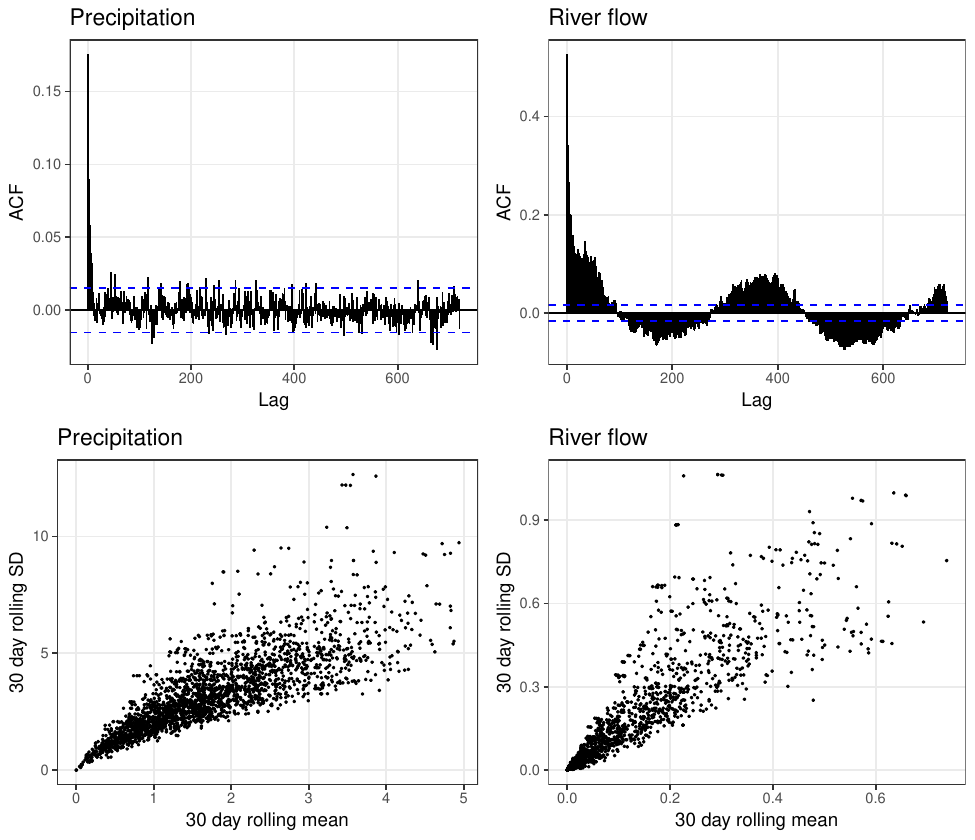}\\[2pt]
        {\small Station 39017}
    \end{minipage}\hfill
    \begin{minipage}[b]{0.46\linewidth}
        \centering
        \includegraphics[width=\linewidth]{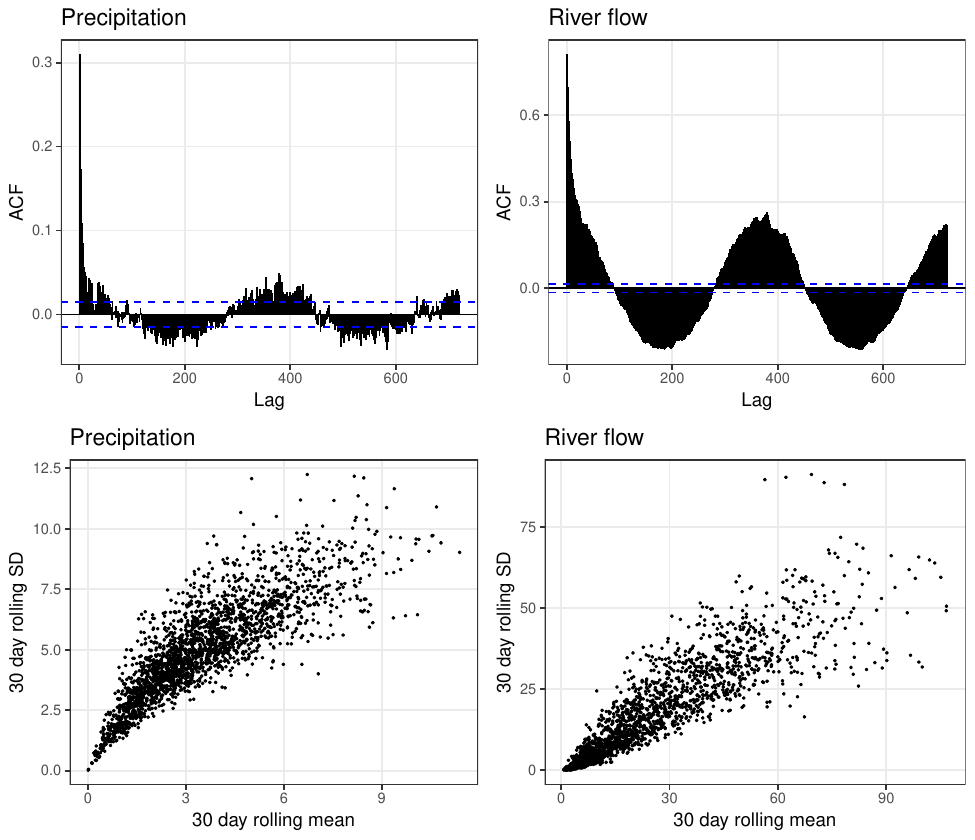}\\[2pt]
        {\small Station 47001}
    \end{minipage}

    \vspace{0.5em}

    \begin{minipage}[b]{0.46\linewidth}
        \centering
        \includegraphics[width=\linewidth]{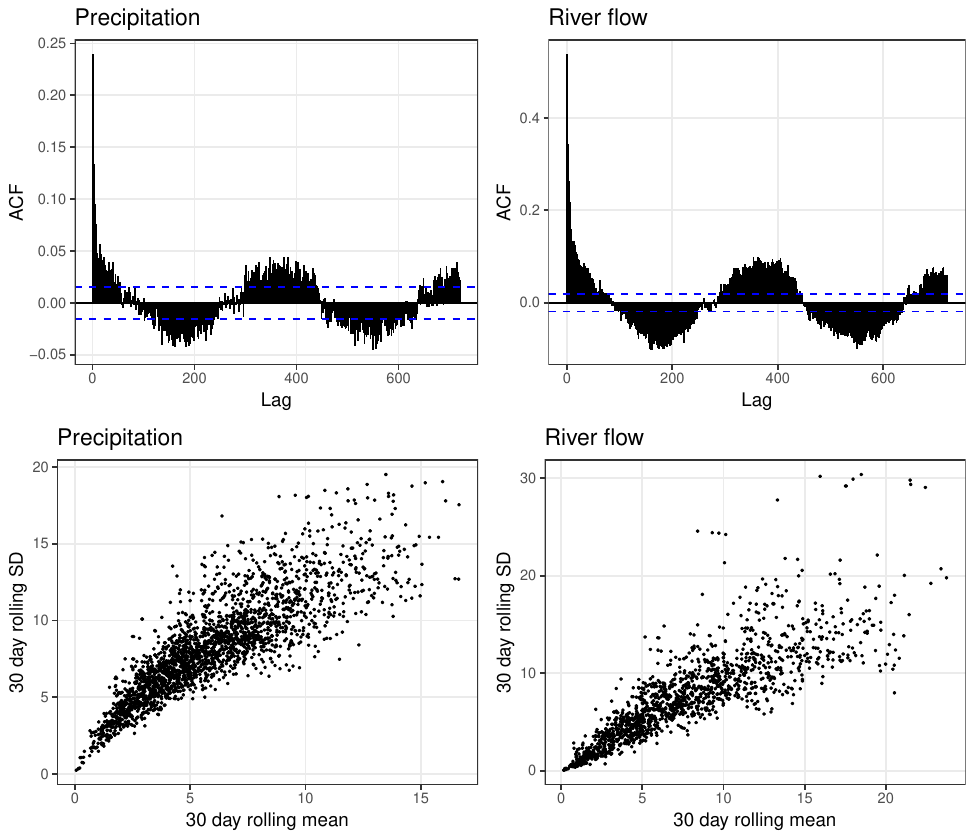}\\[2pt]
        {\small Station 81006}
    \end{minipage}\hfill
    \begin{minipage}[b]{0.46\linewidth}
        \centering
        \includegraphics[width=\linewidth]{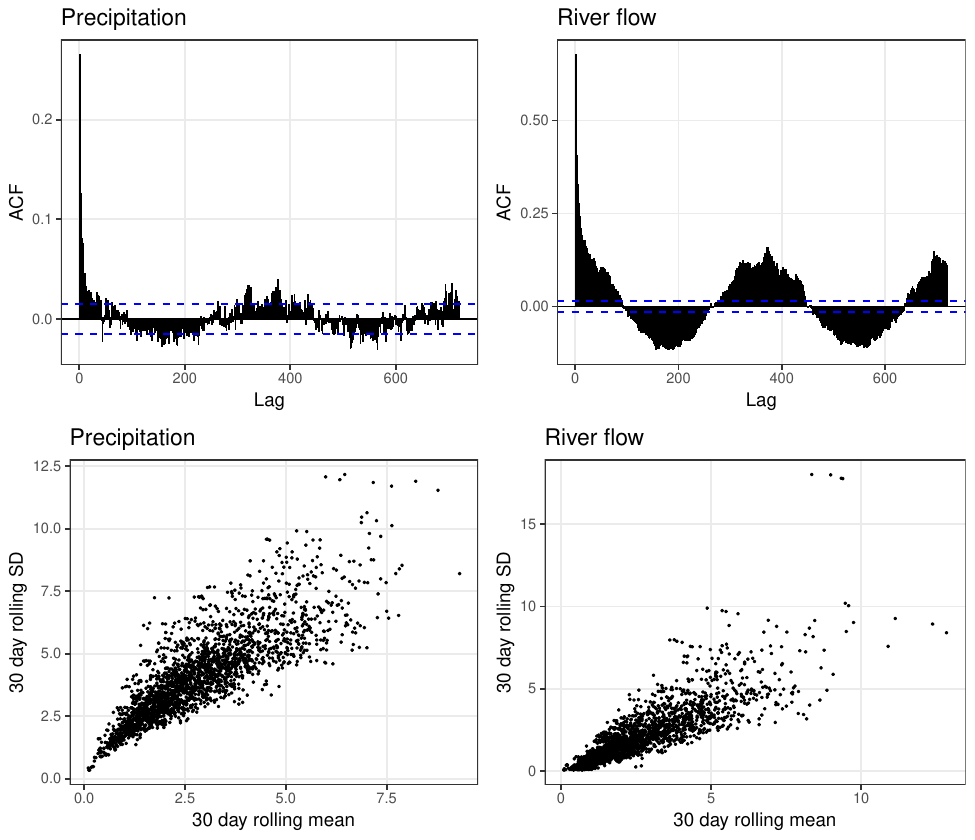}\\[2pt]
        {\small Station 84019}
    \end{minipage}

    \caption{CAMELS-GB daily precipitation and daily river flow volume at six stations; top plots: autocorrelation functions, bottom plots: rolling mean and rolling standard deviation over a 30-day period. Left plots are for precipitation and right plots for river flow.}
    \label{fig:allstations}
\end{figure}

Figure~\ref{fig:allstations} provides us with evidence of annual seasonality in both precipitation and river flow, along with standard deviation increasing with mean, a strong indication of heteroscedasticity.

\begin{figure}[!htbp]
    \centering
    \includegraphics[width=0.5\linewidth]{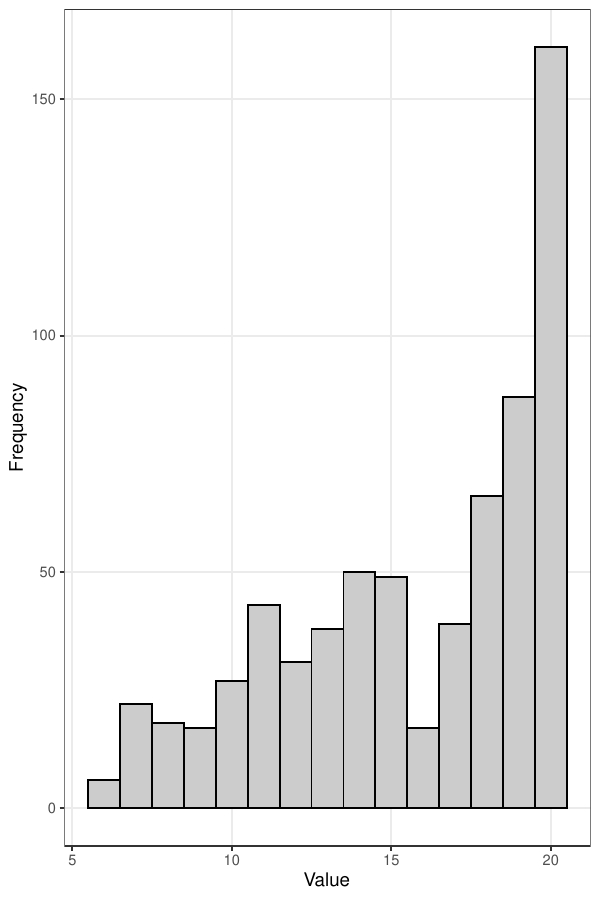}
    \caption{Autoregressive lag chosen by \AIC\ for each station in CAMELS-GB dataset. Maximum set at $20$.}
    \label{fig:aic}
\end{figure}

\begin{figure}[!htbp]
    \centering
    \includegraphics[width=0.8\linewidth]{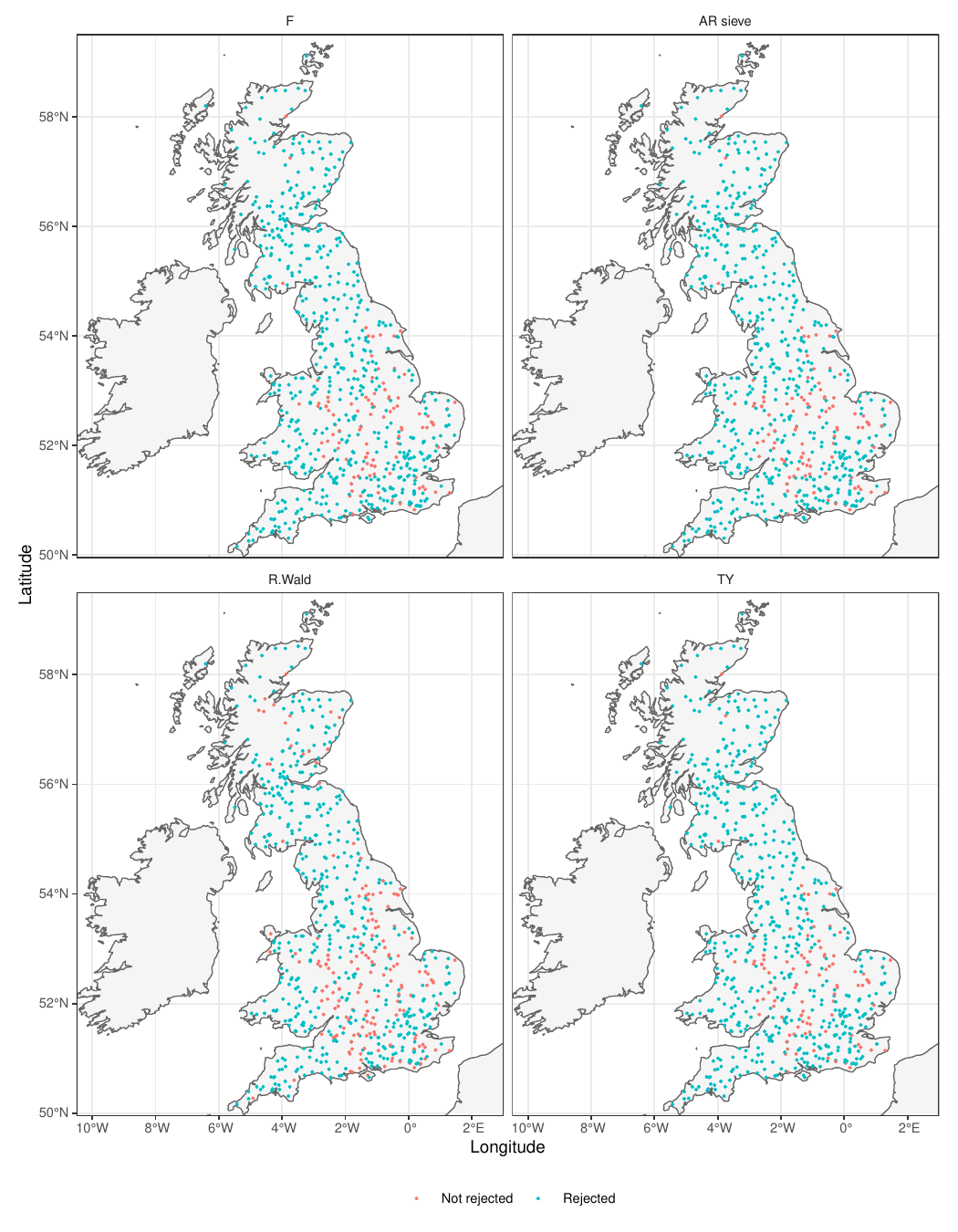}
    \caption{Locations of CAMELS-GB stations rejected under the null hypothesis of river flow does not Granger cause precipitation using existing GC tests. Using significance level $\alpha=0.05$.}
    \label{fig:misctests}
\end{figure}

We also include plots showing the lags chosen by \AIC\ on each station as well as the spatial distribution of $\text{RF} \not \to \text{P}$ rejections for existing tests in Figs.~\ref{fig:aic} and~\ref{fig:misctests} respectively. As an additional note, a Benjamini--Hochberg correction for false discovery rate for the hypothesis test performed gives 548 stations rejected at $\alpha = 0.05$.

\begin{table}[!htbp]
\tbl{Skewness and excess kurtosis of precipitation and flow from station 39017 from CAMELS-GB dataset}
{\begin{tabular}{lcc}
Variable & Skewness & Excess kurtosis \\
\midrule
Precipitation & 3.36 & 15.05 \\
Flow & 4.74 & 36.19 \\
$\log(1+\text{Precipitation})$ & 1.23 & 0.31 \\
$\log(1+\text{Flow})$ & 1.90 & 3.93 \\
\end{tabular}}
\label{tab:kurtosis}
\begin{tabnote}
Excess kurtosis is calculated by subtracting 3 from sampled kurtosis, since this is the kurtosis of any Gaussian random variable.
\end{tabnote}
\end{table}

\end{bibunit}

\end{document}